\documentclass[
    reprint,
    aps,
    prl,
    superscriptaddress,
    amsmath,
    amssymb,
    longbibliography,
    floatfix
]{revtex4-2}

\usepackage{graphicx}
\usepackage{bm}
\usepackage{CJKutf8}
\makeatletter
\ifdefined\pdfnobuiltintounicode
  \AddToHook{cmd/CJK@addcmap/after}{\pdfnobuiltintounicode\font@name}
\fi
\makeatother

\usepackage{mathtools}
\usepackage{xcolor} 
\usepackage[
    colorlinks=true,
    citecolor=blue,  
    linkcolor=blue,  
    urlcolor=blue    
]{hyperref}

\newcounter{theorem}

\newcommand{\prlheading}[1]{%
    \par\textit{#1}---\ignorespaces
}

\makeatletter
\let\prloriginalparagraph\paragraph
\renewcommand{\paragraph}{%
    \@ifstar{\prlheading}{\prloriginalparagraph}%
}
\makeatother

\newcounter{prlappendix}

\begin{document}

\title{Polylogarithmic-Time Preparation of Free-Fermion Ground States with a Single Bath Reset}

\author{Yuanyang Zhou (\begin{CJK*}{UTF8}{gbsn}周远洋\end{CJK*})}
\thanks{These authors contributed equally to this work.}
\affiliation{International Center for Quantum Materials, School of Physics, Peking University, Beijing 100871, China}

\author{Chunyin Chen (\begin{CJK*}{UTF8}{gbsn}陈椿尹\end{CJK*})}
\thanks{These authors contributed equally to this work.}
\affiliation{International Center for Quantum Materials, School of Physics, Peking University, Beijing 100871, China}

\author{Biao Wu (\begin{CJK*}{UTF8}{gbsn}吴飙\end{CJK*})}
\email{wubiao@pku.edu.cn}
\affiliation{International Center for Quantum Materials, School of Physics, Peking University, Beijing 100871, China}
\affiliation{Wilczek Quantum Center, Shanghai Institute for Advanced Studies, University of Science and Technology of China, Shanghai 201315, China}
\affiliation{Hefei National Laboratory, Hefei 230088, China}

\date{\today}

\begin{abstract}
Preparing fermionic ground states from arbitrary mixed states requires both entropy removal and selective occupation of single-particle orbitals. We present a protocol that accomplishes both tasks using a single auxiliary fermionic mode per site and one intermediate bath reset. Two spatially uniform coherent sweeps first empty the system and then fill all orbitals below a prescribed Fermi energy, without requiring knowledge of the single-particle eigenmodes or switching off the system Hamiltonian. For bounded single-particle bandwidth and a size-independent spectral gap at the Fermi energy, we prove that an $L$-mode free-fermion system can be prepared to global trace-distance error $\varepsilon$ in coherent time $O([\log(L/\varepsilon)]^{1+\nu})$ for any fixed $\nu > 0$. Retaining the auxiliary layer further enables reset-free coherent tuning of the filling---even across an extensive particle-number change between gapped Fermi energies---with the same time scaling. The same scaling also extends to preparing ground states at a prescribed particle number without knowing the Fermi energy, given a size-independent lower bound on the gap at the target filling.
\end{abstract}

\maketitle

\paragraph*{Introduction}
A Fermi sea provides a starting point for simulations of correlated electrons~\cite{Wecker2015,Gross2017}. In optical lattices, for example, entropy redistribution~\cite{Ho2009,Bernier2009,Yang2020} and low-entropy band insulators have enabled studies of antiferromagnetism and doping in the Fermi--Hubbard model~\cite{Lubasch2011,Mazurenko2017,Chiu2018,Shao2024,Xu2025Hubbard}. Preparing the Fermi sea itself requires control over both entropy and filling. An unknown initial state may contain holes below the prescribed Fermi energy $E_f$ and particles above it. To prepare the Fermi sea, we must fill these holes, remove the excess particles, and transfer the initial entropy of the system to the bath.

Many ground-state preparation algorithms rely on a suitable initial state. Adiabatic protocols transport a known ground state along a gapped path~\cite{Albash2018,Ge2016Gevrey,Zhou2026}, while spectral filters amplify the ground-state component of a trial state~\cite{Ge2019Filter,Lin2020,Dong2022}. Their costs depend on the minimum gap along the path and the initial ground-state overlap, respectively. For arbitrary mixed inputs, cooling protocols transfer entropy out of the system through engineered dissipation~\cite{Kraus2008,Verstraete2009,Ding2024SingleAncilla},
coherent coupling to a cold bath~\cite{Feng2022Coherent,Feng2024escaping}, or repeated interactions with resettable auxiliaries~\cite{Polla2021,Mi2024,Lloyd2025,Ding2026EndToEnd,
Molpeceres2025,Langbehn2025}. Removing an extensive amount of entropy with a small
bath generally requires repeated resets.

For free fermions, a Slater determinant can be prepared from a reference Fock state in $O(L)$
circuit depth using $O(L^2)$ Givens rotations, provided that the occupied single-particle orbitals are known~\cite{Jiang2018,Kivlichan2018}.
Fermionic cooling has also been explored through engineered dissipation~\cite{Diehl2011},
resonant system--bath interactions~\cite{Marti2025,Mo2026SingleShot}, and randomized bath splittings~\cite{Schloemer2026}. 
Recent advances have established logarithmic mixing times for energy-filtered Lindblad
dynamics~\cite{Zhan2026Rapid} and polylogarithmic preparation times for explicit system--bath
protocols~\cite{Ding2026Free,Yu2026Bath}. Ding \textit{et al.} employ repeated bath
contacts with randomly sampled frequencies~\cite{Ding2026Free}, while Yu \textit{et al.}
eliminate bath resets using two auxiliary modes per system mode~\cite{Yu2026Bath}. Correcting both particle and hole excitations indeed places distinct demands on the bath: under particle-number-conserving tunneling, an empty bath mode can absorb particles whereas an occupied mode supplies them, leaving open whether a single auxiliary layer can perform both tasks in near-logarithmic time from an arbitrary initial state.

\begin{figure}[!t]
    \centering
    \includegraphics[width=\linewidth]{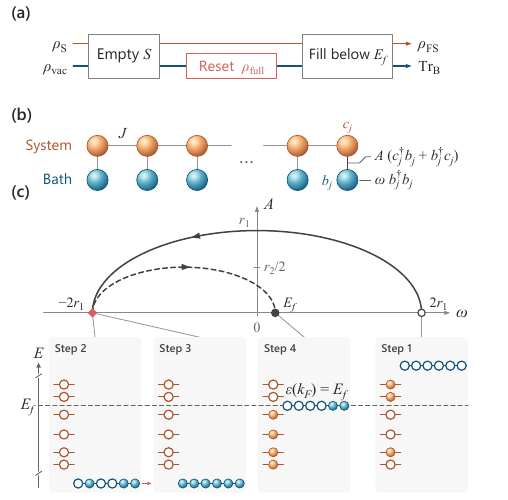}
\caption{Fermi-sea preparation with a single bath reset.
    (a) Two coherent sweeps first empty the system and then fill
    all system orbitals below $E_f$ in the adiabatic limit.
    (b) In a one-dimensional chain, each system mode $c_j$ (orange)
    couples to a local bath mode $b_j$ (blue) with uniform tunneling
    amplitude $A(t)$.
    (c) Control paths in the $(\omega,A)$ plane and orbital occupations.
    The first sweep (solid curve) transfers particles from the system
    to the initially empty bath (Step~1 to Step~2).
    At the red diamond ($A=0$), the bath is reset to full occupancy
    (red arrow, Step~2 to Step~3).
    The second sweep (dashed curve) ends at $\omega=E_f$ with the
    system in the target Fermi sea (Step~4).
    In the lower panels, filled and open circles denote occupied and
    empty orbitals, respectively.}
    \label{fig:protocol}
\end{figure}

In this work, we show that a single auxiliary layer with one fermionic mode per system site suffices to prepare the Fermi sea. Our protocol attains the
resource lower bound of $L$ auxiliary modes for emptying the system in a single coherent sweep.
By separating entropy removal from energy-selective filling via two deterministic coherent sweeps and a single intermediate bath reset [Fig.~\ref{fig:protocol}(a)], the same auxiliary layer first absorbs all initial particles and entropy and subsequently supplies the particles needed to establish the target filling. Crucially, because both the empty and completely filled bath states are invariant under single-particle basis rotations, spatially uniform tunneling decomposes the many-body dynamics into independent orbital pairs that evolve in parallel in the unknown eigenbasis. Since their minimum gaps during the return sweep depend only on the distances of the single-particle energies from $E_f$, the protocol requires no resolution of neighboring energy levels.

For an $L$-mode number-conserving free-fermion system, let $h$ denote the single-particle Hamiltonian and $\epsilon_k$ its eigenenergies. Assuming $\|h\|\leq\Lambda$ and $\min_k|\epsilon_k-E_f|\geq\Delta>0$, with both bounds independent of $L$, we prove that our protocol prepares the target Fermi sea from an arbitrary initial state to within a global trace distance $\varepsilon$ in coherent time
\begin{equation}
    T=O\!\left([\log(L/\varepsilon)]^{1+\nu}\right)
    \label{eq1}
\end{equation}
for any fixed $\nu>0$. Only two bounded global controls are required, determined by $E_f$, $\Lambda$, and $\Delta$. The system Hamiltonian remains on throughout, and neither geometric locality nor knowledge of its single-particle eigenstates is required. For comparison, a grand-canonical thermal state at chemical potential $E_f$ achieves the same accuracy whenever $k_BT_{\rm th}\leq\Delta/\ln(L/\varepsilon)$~\cite{SupplementalMaterial}. 

Beyond preparing a fixed Fermi sea, retaining the bath after the return sweep enables coherent tuning of the filling via a single additional sweep, without further resets; even an extensive change in particle number obeys Eq.~\eqref{eq1} when both endpoint Fermi energies are gapped. 
This bound also holds for ground-state preparation at a prescribed particle number $M$ without prior knowledge of the Fermi energy, provided a size-independent positive lower bound on
$\epsilon_{M+1}-\epsilon_M$ is known.

\paragraph*{Model}
Consider $L$ modes of spinless fermions ($\hbar=1$) with a number-conserving quadratic Hamiltonian $H_S = \sum_{i,j=1}^{L} h_{ij} c_i^\dagger c_j = \sum_{k=1}^{L} \epsilon_k d_k^\dagger d_k$, where $d_k$ annihilates the $k$-th single-particle eigenmode. For a prescribed chemical potential $E_f$, our target is the unique ground state of $H_S - E_f \hat{N}_S$ in which every mode with $\epsilon_k < E_f$ is occupied and every mode with $\epsilon_k > E_f$ is empty.

In the bilayer architecture of Fig.~\ref{fig:protocol}(b), each system site $j$ couples to a local auxiliary fermionic mode $b_j$ of zero bare energy ($H_B = 0$) solely through particle-number-conserving tunneling with spatially uniform amplitude $A(t)$ and phase $\phi(t)$. Moving to the bath-rotating frame via $e^{i\phi(t)\hat{N}_B}$ removes the tunneling phase and endows all bath modes with a common on-site energy $\omega(t) = -\dot{\phi}(t)$, yielding
\begin{equation}
H(t) = H_S + \omega(t)\hat{N}_B + A(t)\sum_{j}(c_j^\dagger b_j + \mathrm{H.c.}),
\label{eq2}
\end{equation}
without altering the reduced system state. Rotating the bath by the same single-particle unitary that diagonalizes $h$ defines partner modes $a_k$ satisfying $\sum_j c_j^\dagger b_j = \sum_k d_k^\dagger a_k$. Consequently, $H(t) = \sum_k H_k(t)$ decomposes into $L$ commuting orbital pairs $(d_k, a_k)$, each conserving its pair occupation $Q_k = d_k^\dagger d_k + a_k^\dagger a_k$. Both the empty ($Q_k = 0$) and doubly occupied ($Q_k = 2$) sectors are dynamically inert. All nontrivial transfer takes place in the singly occupied sector $Q_k = 1$, spanned by $|S_k\rangle = d_k^\dagger |0,0\rangle_k$ and $|B_k\rangle = a_k^\dagger |0,0\rangle_k$, where each pair is governed by
\begin{equation}
\begin{aligned}
    h_k(t) &= \begin{pmatrix} \epsilon_k & A(t) \\ A(t) & \omega(t) \end{pmatrix} \\ 
D_k(t) &= \sqrt{[\omega(t) - \epsilon_k]^2 + 4A(t)^2}.
\end{aligned}
\end{equation}
At resonance ($\omega = \epsilon_k$), tunneling opens an avoided crossing of size $2|A|$; at decoupled endpoints ($A = 0$), the lower eigenstate is exactly $|S_k\rangle$ when $\omega > \epsilon_k$ and $|B_k\rangle$ when $\omega < \epsilon_k$. The uniform real-space controls in Eq.~\eqref{eq2} drive all $L$ two-level systems in parallel without prior knowledge or individual addressing of the eigenmodes.

\paragraph*{Two-stage protocol}
The protocol separates entropy removal from energy-selective filling through two coherent sweeps and a single intermediate bath reset [Fig.~\ref{fig:protocol}(c)].
The same auxiliary layer first absorbs particles from the system and then supplies those needed
to form the target Fermi sea. In both sweeps, $\theta$ increases from $0$ to $\pi$.
\begin{enumerate}
\item[(i)] \textit{Empty the system.}
Starting from an arbitrary system state and an empty bath, we sweep the bath energy from above
to below the entire single-particle spectrum along
\begin{equation}
\omega_1=2r_1\cos\theta,\qquad
A_1=r_1\sin\theta,
\label{eq4}
\end{equation}
with $2r_1>\Lambda$. Every occupied system orbital traverses an avoided crossing with its bath partner, while empty pairs remain empty. In the adiabatic limit, all particles and the
initial entropy are transferred to the bath, leaving the system in the vacuum state.

\item[(ii)] \textit{Reset the bath.}
With the two layers decoupled ($A=0$), we reset the bath to full occupancy and shift its energy to $E_f-2r_2$.

\item[(iii)] \textit{Fill the system below $E_f$.}
Starting from $|\mathrm{vac}\rangle_S |\mathrm{full}\rangle_B$, we raise the bath energy to $E_f$ along
\begin{equation}
\omega_2=E_f-r_2(1+\cos\theta),\qquad
A_2=\frac{r_2}{2}\sin\theta,
\label{eq5}
\end{equation}
with $r_2\geq\Lambda+|E_f|$. The bath initially lies below the entire system spectrum, so each orbital pair starts in its lower eigenstate $|B_k\rangle$. Only orbitals with $\epsilon_k<E_f$ encounter an avoided crossing and acquire a particle from the bath. For $\epsilon_k>E_f$, the sweep ends before resonance, leaving the particle in the bath. Thus, in the adiabatic limit, tracing out the bath yields the target Fermi sea.
\end{enumerate}

The minimum orbital-pair gaps along the two sweeps determine the preparation time. For the first sweep, the minimum gap over all pairs is $2r_1-\|h\|$. For the return sweep, each pair attains its minimum gap $|\epsilon_k-E_f|$ at $\theta=\pi$ (see Supplemental Material~\cite{SupplementalMaterial}).
Choosing $r_1=\Lambda$ and $r_2=2\Lambda$ therefore guarantees minimum gaps of at least
$\Lambda$ and $\Delta$, respectively, with control amplitudes independent of $L$.
The preparation time is thus insensitive to the spacing between neighboring single-particle
levels away from the Fermi energy.
The intermediate bath reset at $A=0$ can be implemented by injecting particles independently at all bath sites in parallel at a size-independent rate $\Gamma$~\cite{Coppola2023Wigner}. For a reset error of order $\varepsilon$ in global trace distance, a duration $T_{\mathrm{reset}} = O(\Gamma^{-1}\log(L/\varepsilon))$ suffices~\cite{Kastoryano2012Cutoff}, which preserves the time scaling of Eq.~\eqref{eq1}.

\paragraph*{Near-logarithmic preparation time}
Let $p_1$ be the maximum probability that an occupied system orbital retains its particle after the first sweep. Let $p_2$ be the maximum probability of an incorrect final occupation in the return sweep from an empty system and a full bath. To achieve near-logarithmic time scaling, we parameterize both sweeps as $\theta(t)=\pi F_\nu(t/T_i)$, where $T_i$ is the duration of sweep $i$ and $F_\nu$ is an endpoint-flat Gevrey-$(1+\nu)$ schedule with fixed $\nu>0$~\cite{Elgart2012,Wiebe2012,Ge2016Gevrey} (see Supplemental Material~\cite{SupplementalMaterial}). For each sweep, the orbital-pair Hamiltonians in units of $r_i$ share uniform Gevrey derivative bounds and an $L$-independent normalized gap lower bound. The Gevrey adiabatic theorem~\cite{Ge2016Gevrey} then gives
\begin{equation}
    p_i \le C_\nu \exp\!\left[-b_\nu (r_i T_i)^{1/(1+\nu)}\right],
    \label{eq:single_error}
\end{equation}
where $C_\nu,b_\nu>0$ depend on $\nu$ and $\Delta/\Lambda$ but are independent of the orbital and of $L$.

The two sweeps contribute differently to the global preparation error. After the first sweep, each orbital retains at most a fraction $p_1$ of its initial mean occupation, even for a correlated input. The expected residual particle number is therefore at most $Lp_1$, placing the system within trace distance $\sqrt{Lp_1}$ of the vacuum. An ideal bath reset carries this bound over to the input of the return sweep. For the ideal input, each orbital pair evolves independently with one particle. Tracing out the bath leaves a state diagonal in the orbital occupation basis, whose trace distance from the target equals the probability of at least one incorrect occupation, bounded by $Lp_2$. By contractivity and the triangle inequality,
\begin{equation}
    D(\rho_S^{\mathrm{out}},P_f)\leq\sqrt{Lp_1}+Lp_2,
    \label{eq6}
\end{equation}
where $P_f$ projects onto the target Fermi sea.

\begin{figure}[htbp]
    \centering
    \includegraphics[width=\linewidth]{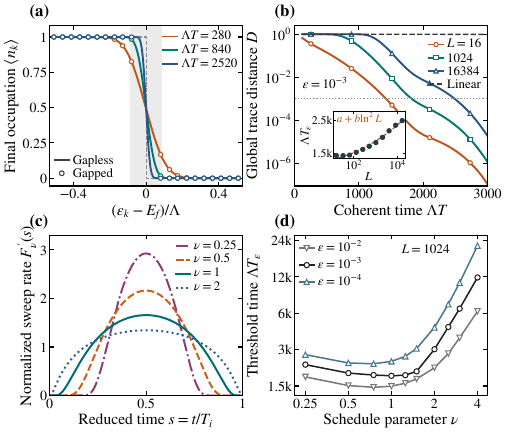}
    \caption{Finite-time Fermi-sea preparation from a maximally mixed state in a periodic tight-binding chain with $J=1$, $E_f=u=1.47$, $\Lambda=4$, and $T_1:T_2=1:6$.
    (a) Final orbital occupations for the gapless ($v=0$, lines) and gapped ($v=0.32$, circles) chains at $L=1024$ with $\nu=1$. Shading indicates the spectral gap.
    (b) Global trace distance $D$ for the gapped chain with $\nu=1$, compared with a linear sweep (black dashed curve). Inset: threshold time $\Lambda T_\varepsilon$ at $\varepsilon=10^{-3}$ versus $L$, fitted to $a+b(\ln L)^2$, with $a=1237.2$ and $b=13.21$.
    (c) Normalized sweep rate $F'_\nu(s)$ for different Gevrey orders $1+\nu$.
    (d) Threshold time $\Lambda T_\varepsilon$ versus $\nu$ for three target accuracies at $L=1024$ in the gapped chain.}
    \label{fig2}
\end{figure}

The accumulation of orbital errors with system size can thus be compensated by a near-logarithmic increase in the sweep durations. Requiring each contribution in Eq.~\eqref{eq6} to be at most $\varepsilon/2$ and inverting the single-orbital bound in Eq.~\eqref{eq:single_error} establishes Eq.~\eqref{eq1} for any fixed $\nu>0$. Although smaller $\nu$ improves the asymptotic scaling, the optimal choice at finite system sizes depends on the target accuracy [Fig.~\ref{fig2}(c,d)].

\paragraph*{Coherent control of the filling}
Once a Fermi sea has been prepared, its particle number can also be increased or decreased coherently by a single additional sweep, without emptying the system or resetting the bath. Suppose that the return sweep ends at $E_i$ and the auxiliary layer is retained. In the adiabatic limit, each orbital pair contains exactly one particle, occupying the system mode for
$\epsilon_k<E_i$ and its bath partner for $\epsilon_k>E_i$. The bath thus supplies both particles and holes required to change the filling.

To transform the initial Fermi sea at $E_i$ into the one at $E_f$, we choose
\begin{equation}
\begin{aligned}
\omega(\theta)
&=\frac{E_i+E_f}{2}
-\frac{E_f-E_i}{2}\cos\theta,\\
A(\theta)
&=\frac{|E_f-E_i|}{4}\sin\theta,
\end{aligned}
\label{eq:filling_control}
\end{equation}
with $\theta$ increasing from $0$ to $\pi$. For $E_f>E_i$, particles are transferred from the
bath into system orbitals with $E_i<\epsilon_k<E_f$, whereas the reverse sweep removes particles from orbitals with $E_f<\epsilon_k<E_i$. All other system occupations return to their initial
values in the adiabatic limit.

Along this path, the instantaneous pair splitting satisfies
\begin{equation}
D_k^2(\theta)
={}(\epsilon_k-E_i)^2\cos^2\frac{\theta}{2}
+(\epsilon_k-E_f)^2\sin^2\frac{\theta}{2}.
\label{eq:filling_gap}
\end{equation}
Equation~\eqref{eq:filling_gap} shows that each pair reaches its minimum gap at one of the two endpoints, independent of the number and spacing of intermediate single-particle levels. In fact, the preparation sweeps in Eqs.~\eqref{eq4} and~\eqref{eq5} belong to the same semicircular family in the $(\omega,2A)$ plane---with endpoints $(2r_1,-2r_1)$ and $(E_f-2r_2,E_f)$, respectively---so this endpoint-gap principle underlies both state preparation and filling control. Consequently, a single sweep can transfer an extensive number of particles in near-logarithmic time whenever both endpoints remain uniformly gapped, while preserving the complementary layer occupations for successive reset-free filling changes (see Supplemental Material~\cite{SupplementalMaterial}).

\paragraph*{Unknown Fermi energy and self-certified search}
In many applications, the desired particle number $M$ is known, whereas the corresponding Fermi energy is not. Given a positive lower bound $\Delta_0$ on the single-particle gap $\epsilon_{M+1}-\epsilon_M$, we can prepare the $M$-particle ground state using a binary search supplemented by global particle-number measurements.

Starting with the interval $[-\Lambda,\Lambda]$, we perform the two-stage protocol at each trial with the midpoint $\mu$ as the return-sweep endpoint. Once the two layers are decoupled, we nondestructively measure the total system particle number $\hat{N}_S$. If the measured number $m$ is smaller (larger) than $M$, we retain the upper (lower) half of the interval. If $m=M$, we halt and retain the resulting state. Since the first sweep can empty an arbitrary system state, the post-measurement state can be reused directly in the next trial after reinitializing the bath.

A potential difficulty is that the trial energy $\mu$ may coincide with a single-particle level, closing the corresponding orbital-pair gap. However, all orbitals outside the energy window $(\mu-w,\mu+w)$, with $w=\Delta_0/4$, remain uniformly gapped. Since this window is narrower than the target gap, it cannot contain orbitals from both the lowest $M$ levels and the remaining spectrum. Consequently, whenever all orbitals outside the window are correctly occupied, either the lowest $M$ orbitals are already filled or all higher orbitals are empty. In either case, measuring exactly $M$ particles uniquely identifies the target ground state, even if the occupations within the window are uncertain.

Under this condition, the search is guaranteed to halt within $K=\lceil\log_2(4\Lambda/\Delta_0)\rceil$ trials. Accounting for finite-time errors over the entire search (see Supplemental Material~\cite{SupplementalMaterial}), we obtain a success probability of at least $1-\varepsilon/2$ and a conditional trace-distance error below $\varepsilon$ in total coherent time
\begin{equation}
    T_{\mathrm{coh}}
    \leq K(T_1+T_2)
    =O\!\left(\log^{1+\nu}\frac{L}{\varepsilon}\right)
    \label{eq:main-unknown-Ef}
\end{equation}
for any fixed $\nu>0$ and size-independent $\Lambda$ and $\Delta_0$.
Thus, the absence of prior knowledge of the Fermi energy does not alter the asymptotic time scaling.

\paragraph*{Numerical results}
To illustrate the cooling dynamics, we consider a periodic tight-binding chain,
\begin{equation}
    H_S = -J\sum_{j=1}^{L}
    (c_j^\dagger c_{j+1}+\mathrm{H.c.})
    +\sum_{j=1}^{L}[u+(-1)^jv]c_j^\dagger c_j,
\end{equation}
with $c_{L+1}=c_1$ and $J=1$. At half filling ($E_f=u$), the uniform chain ($v=0$) is gapless, while a staggered potential opens a spectral gap of $2|v|$ centered at the Fermi energy. We initialize the system in the maximally mixed state $\rho_S(0)=I/2^L$ and compare the cooling dynamics in these two regimes.

The minimum pair gap $|\epsilon_k-E_f|$ suggests that orbitals near the Fermi energy are the most difficult to cool. This behavior is particularly evident in the gapless chain [Fig.~\ref{fig2}(a)], where a sharp Fermi-sea occupation profile gradually develops from an initially uniform infinite-temperature distribution. As the evolution time increases, deviations from the target occupations become confined to a progressively narrower energy window around $E_f$. Opening a spectral gap eliminates the slowly converging modes near the Fermi energy, allowing all orbital occupations to rapidly approach their target values.

Even in the presence of a spectral gap, the efficiency of adiabatic particle transfer depends sensitively on the temporal profile of the sweep. To illustrate this dependence, we compare the Gevrey-2 schedule ($\nu=1$) with a linear ramp along the same semicircular path [Fig.~\ref{fig2}(b)]. For the gapped chain at $L=1024$ and
$\Lambda T\simeq1.87\times10^3$, the Gevrey-2 schedule
achieves a global trace distance of
$D\simeq8.0\times10^{-4}$, corresponding to an effective
temperature of $k_BT_{\rm eff}\simeq0.0295J$ based on
trace-distance matching~\cite{SupplementalMaterial}, whereas the linear ramp yields $D\simeq0.9998$. The vanishing derivatives of the Gevrey schedule at both endpoints suppress diabatic transitions, whose contributions to the global preparation error accumulate across the entire system.

Since all orbital pairs evolve in parallel, the system-size dependence of the preparation time arises from the accumulation of individual orbital errors. At a fixed global accuracy of $\varepsilon=10^{-3}$, increasing the system size from $L=16$ to $L=16\,384$ increases the required preparation time by only a factor of $1.75$ [inset of Fig.~\ref{fig2}(b)]. This weak size dependence is consistent with the $O(\log^2(L/\varepsilon))$ bound for the Gevrey-2 schedule.

Although decreasing $\nu$ improves the asymptotic scaling, it does not necessarily lead to faster preparation at finite system sizes. As $\nu$ decreases, the normalized sweep rate $F'_\nu(s)$ becomes increasingly concentrated near the midpoint of the evolution [Fig.~\ref{fig2}(c)], resulting in a larger peak sweep rate at fixed evolution time. The competition between this increasingly rapid passage and the improved asymptotic scaling gives rise to a broad minimum in $T_\varepsilon$ as a function of $\nu$ [Fig.~\ref{fig2}(d)]. For the parameters considered here, the standard Gevrey-2 schedule performs close to optimally, with the minimum shifting toward smaller $\nu$ as the target accuracy becomes more stringent (see Supplemental Material~\cite{SupplementalMaterial}).

\paragraph*{Discussion and conclusion}
Decoupling entropy removal from spectral filtering turns the single auxiliary layer from a one-way entropy sink into a reusable coherent particle reservoir. Retaining this layer provides a coherent microscopic counterpart to electrostatic gating in condensed-matter physics~\cite{Novoselov2004,Ahn2006,Checkelsky2011}: uniform controls tune the filling reversibly---even across extensive particle-number changes---without additional bath resets, while pairing the evacuation sweep with global number readout enables self-certified ground-state preparation at an unknown Fermi energy.
The bilayer architecture of Eq.~\eqref{eq2} maps naturally onto ultracold fermionic atoms in bilayer optical lattices~\cite{Gall2021} or optical tweezer arrays~\cite{Spar2022,Yan2022}, as well as coupled quantum-dot platforms~\cite{Hensgens2017}. In cold-atom realizations, spatially uniform Raman-assisted tunneling~\cite{Aidelsburger2013,Miyake2013} directly implements $A(t)e^{i\phi(t)}$, while chirping the two-photon detuning generates the common bath energy $\omega(t) = -\dot{\phi}(t)$ without switching off $H_S$ or addressing individual modes; the single intermediate reset at $A = 0$ corresponds to layer-selective optical pumping or band-insulator loading~\cite{Chiu2018}, and the unknown-$E_f$ extension relies only on global nondestructive number readout~\cite{Mekhov2009,Field1993}.

A natural next step is to extend the protocol to weakly interacting gapped fermions. Although interactions generally break the conservation of individual orbital-pair occupations, the noninteracting return sweep follows a unique gapped many-body ground state in the $Q=L$ sector for $\theta\in[0,\pi)$ (closing only at the decoupled endpoint $\theta=\pi$ due to the degenerate bath modes). Whether this ground-state path remains stable under weak interactions and whether the polylogarithmic preparation time can be retained are important open questions.

In summary, two spatially uniform coherent sweeps and a single bath reset suffice to prepare gapped free-fermion ground states from arbitrary mixed inputs in near-logarithmic time.
Retaining the auxiliary layer further enables coherent transformations between gapped Fermi
seas with the same time scaling, even when the number of particles transferred is extensive.

\paragraph*{Acknowledgments}
\label{Acknowledgements}
This work is supported by the National Natural Science Foundation of China (Grants No. 92365202, No. 12475011, and No. 11921005), the National Key R\&D Program of China (2024YFA1409002), Shanghai Municipal Science and Technology Major Project (Grant No. 25LZ2601100).

\bibliography{reference}

\clearpage
\onecolumngrid
\begin{center}
    {\Large\bfseries Supplemental Material For\par}
    \vspace{0.5em}
    {\large\bfseries Polylogarithmic-Time Preparation of Free-Fermion Ground States with a Single Bath Reset\par}
    \vspace{0.4em}
\end{center}

\vspace{0.8em}

\setcounter{equation}{0}
\renewcommand{\theequation}{S\arabic{equation}}
\renewcommand{\theHequation}{supp.\arabic{equation}}

\setcounter{figure}{0}
\renewcommand{\thefigure}{S\arabic{figure}}
\renewcommand{\theHfigure}{supp.\arabic{figure}}

\setcounter{table}{0}
\renewcommand{\thetable}{S\arabic{table}}
\renewcommand{\theHtable}{supp.\arabic{table}}

\setcounter{secnumdepth}{2}
\renewcommand{\thesection}{S\arabic{section}}

\section{Model and Protocol}
\label{sec:model_protocol}

\subsection{System--bath Hamiltonian and rotating frame.}
Consider a system of $L$ spinless fermionic modes coupled to an auxiliary bath of the same size. Let $c_j$ annihilate a fermion on system site $j \in \{1,\dots,L\}$ and $b_j$ annihilate a fermion on the corresponding bath site, obeying the canonical fermionic anticommutation relations $\{c_i,c_j^\dagger\} = \{b_i,b_j^\dagger\} = \delta_{ij}$ and $\{c_i,b_j\} = \{c_i,b_j^\dagger\} = 0$. Setting $\hbar = 1$, the laboratory-frame Hamiltonian is $H_{\mathrm{lab}}(t) = H_S + H_B + H_{SB}(t)$, with
\begin{align}
H_S &= \sum_{i,j=1}^{L} h_{ij} c_i^\dagger c_j, \nonumber \\
H_B &= 0, \label{eq:S_Hlab} \\
H_{SB}(t) &= A(t) \sum_{j=1}^{L} \left[ e^{i\phi(t)} c_j^\dagger b_j + e^{-i\phi(t)} b_j^\dagger c_j \right]. \nonumber
\end{align}
Here $h = (h_{ij})$ is a time-independent $L\times L$ Hermitian single-particle Hamiltonian with bounded operator norm $\|h\| \le \Lambda$, which remains on throughout the protocol. The bath modes have zero bare on-site energy and no intra-bath hopping; each bath site exchanges particles only with its partner system site via a spatially uniform tunneling amplitude $A(t) \in \mathbb{R}$ and phase $\phi(t) \in \mathbb{R}$.

It is convenient to convert the tunneling phase into a uniform bath on-site energy via a rotating-frame transformation. Define the total bath particle-number operator $\hat{N}_B = \sum_{j=1}^{L} b_j^\dagger b_j$ and transform the state according to $|\psi_{\mathrm{rot}}(t)\rangle = R(t)|\psi_{\mathrm{lab}}(t)\rangle$, where $R(t) = e^{i\phi(t)\hat{N}_B}$. Using $R b_j R^\dagger = e^{-i\phi(t)} b_j$ and $R c_j R^\dagger = c_j$, the phase factors cancel from the tunneling term, while the time dependence of the frame contributes $i\dot{R}R^\dagger = -\dot{\phi}(t)\hat{N}_B$. The Hamiltonian in the rotating frame is therefore
\begin{equation}
H(t) 
= H_S + \omega(t)\hat{N}_B + A(t)\sum_{j=1}^{L}\left(c_j^\dagger b_j + b_j^\dagger c_j\right),
\qquad \omega(t) = -\dot{\phi}(t).
\label{eq:S_Hrot}
\end{equation}
Thus, chirping the laboratory tunneling phase uniformly sweeps all bath modes through a common energy $\omega(t)$. Because $R(t)$ acts exclusively on the bath, the reduced system density matrix $\rho_S(t) = \mathrm{Tr}_B[\rho(t)]$ is identical in the laboratory and rotating frames.

\subsection{Mode decomposition and two-level reduction.}
Let $U$ be a unitary matrix that diagonalizes the single-particle system Hamiltonian, $U^\dagger h U = \mathrm{diag}(\epsilon_1, \dots, \epsilon_L)$, with $\epsilon_k \in [-\Lambda,\Lambda]$. Applying the same single-particle basis rotation to both layers defines eigenmodes $d_k$ and bath partner modes $a_k$ via
\begin{equation}
c_j = \sum_{k=1}^{L} U_{jk} d_k, \qquad b_j = \sum_{k=1}^{L} U_{jk} a_k.
\label{eq:S_basis}
\end{equation}
In this basis, $H_S = \sum_{k=1}^{L} \epsilon_k d_k^\dagger d_k$ and $\hat{N}_B = \sum_{k=1}^{L} a_k^\dagger a_k$. The spatially uniform real-space coupling transforms diagonally by unitarity of $U$:
\begin{equation}
\sum_{j=1}^{L} c_j^\dagger b_j
= \sum_{k,q=1}^{L} \left(\sum_{j=1}^{L} U_{jk}^* U_{jq}\right) d_k^\dagger a_q
= \sum_{k=1}^{L} d_k^\dagger a_k,
\label{eq:S_coupling}
\end{equation}
where the inner sum equals $\delta_{kq}$. Consequently, each system eigenmode $d_k$ couples solely to its bath partner $a_k$ with the same amplitude $A(t)$ for all $k$. The transformation $U$ is used strictly for analysis; implementing Eq.~\eqref{eq:S_Hlab} requires no knowledge of $U$ or the eigenenergies $\epsilon_k$.

The total Hamiltonian thus decomposes into $L$ mutually commuting orbital-pair Hamiltonians, $H(t) = \sum_{k=1}^{L} H_k(t)$, with
\begin{equation}
H_k(t) = \epsilon_k d_k^\dagger d_k + \omega(t) a_k^\dagger a_k + A(t)\left(d_k^\dagger a_k + a_k^\dagger d_k\right).
\label{eq:S_Hk}
\end{equation}
Each $H_k(t)$ conserves its pair particle number $Q_k = d_k^\dagger d_k + a_k^\dagger a_k \in \{0,1,2\}$. In the empty sector ($Q_k=0$), $H_k(t) = 0$; in the doubly occupied sector ($Q_k=2$), Pauli exclusion forbids tunneling and $H_k(t)$ merely contributes a scalar energy $\epsilon_k + \omega(t)$ to $|1,1\rangle_k = d_k^\dagger a_k^\dagger |0,0\rangle_k$. All nontrivial population transfer occurs within the singly occupied subspace $Q_k=1$, spanned by the ordered basis $\{|S_k\rangle, |B_k\rangle\}$ where $|S_k\rangle = d_k^\dagger |0,0\rangle_k$ and $|B_k\rangle = a_k^\dagger |0,0\rangle_k$. Restricted to this subspace, $H_k(t)$ takes the $2\times 2$ form
\begin{equation}
h_k(t) = \begin{pmatrix} \epsilon_k & A(t) \\ A(t) & \omega(t) \end{pmatrix},
\qquad
D_k(t) = \sqrt{[\omega(t) - \epsilon_k]^2 + 4A(t)^2},
\label{eq:S_hk}
\end{equation}
where $D_k(t)$ is the instantaneous energy splitting between the two eigenbranches. At resonance ($\omega = \epsilon_k$), tunneling opens an avoided crossing of size $2|A|$; at any decoupled endpoint ($A=0$), the lower instantaneous eigenstate is exactly $|S_k\rangle$ when $\omega > \epsilon_k$ and $|B_k\rangle$ when $\omega < \epsilon_k$.

\subsection{Two-stage sweeping protocol}
For a prescribed Fermi energy $E_f \in [-\Lambda,\Lambda]$ separated from the single-particle spectrum by at least $\Delta > 0$ (i.e., $\delta_f \equiv \min_k |\epsilon_k - E_f| \ge \Delta$), our target is the unique Fermi-sea ground state of $H_S - E_f \hat{N}_S$:
\begin{equation}
|\mathrm{FS}(E_f)\rangle = \prod_{\epsilon_k < E_f} d_k^\dagger |\mathrm{vac}\rangle_S,
\qquad P_f = |\mathrm{FS}(E_f)\rangle\langle\mathrm{FS}(E_f)|.
\label{eq:S_target}
\end{equation}
To prepare $P_f$ from an arbitrary (possibly mixed and correlated) initial system state $\rho_S(0)$, we execute two coherent sweeps of independent durations $T_1$ and $T_2$, separated by a single intermediate bath reset. In each sweep $i \in \{1,2\}$, we introduce the dimensionless time $s = t/T_i \in [0,1]$ and parameterize the control path $(\omega_i(\theta), A_i(\theta))$ by a monotonically increasing angle $\theta(s) = \pi F(s) \in [0,\pi]$, where $F:[0,1]\to[0,1]$ is a smooth endpoint-flat switching schedule satisfying $F(0)=0$, $F(1)=1$, and $F^{(m)}(0)=F^{(m)}(1)=0$ for all $m \ge 1$ (explicitly specified as the Gevrey-2 schedule in Sec.~\ref{sec:finite_time} and generalized to Gevrey-$(1+\nu)$ schedules in Sec.~\ref{sec:generalized_gevrey}).

\begin{enumerate}
\item[(i)] \textit{Stage~I: Empty the system.} Initialize the bath in its vacuum $|\mathrm{vac}\rangle_B$ and drive the layers along
\begin{equation}
\omega_1(\theta) = 2r_1 \cos\theta, \qquad A_1(\theta) = r_1 \sin\theta, \qquad 2r_1 > \Lambda.
\label{eq:S_path1}
\end{equation}
The layers are decoupled ($A_1=0$) at both endpoints, with the bath level starting at $\omega_1(0) = 2r_1 > \Lambda$ (above every $\epsilon_k$) and ending at $\omega_1(\pi) = -2r_1 < -\Lambda$ (below every $\epsilon_k$). Substituting Eq.~\eqref{eq:S_path1} into Eq.~\eqref{eq:S_hk} yields the squared instantaneous splitting
\begin{equation}
D_{1,k}^2(\theta) = (2r_1\cos\theta - \epsilon_k)^2 + 4r_1^2\sin^2\theta
= 4r_1^2 + \epsilon_k^2 - 4r_1\epsilon_k\cos\theta.
\label{eq:S_D1}
\end{equation}
Minimizing over $\theta \in [0,\pi]$ gives $\min_\theta D_{1,k}(\theta) = 2r_1 - |\epsilon_k|$, so every orbital pair remains uniformly gapped by at least
\begin{equation}
\Delta_1 \equiv \min_{k,\theta} D_{1,k}(\theta) = 2r_1 - \|h\| > 0.
\label{eq:S_Delta1}
\end{equation}
Physically, in the bare-control limit ($\epsilon_k = 0$), the gap is identically $2r_1$ and the lower eigenstate rotates smoothly as $\cos(\theta/2)|S_k\rangle - \sin(\theta/2)|B_k\rangle$ from $|S_k\rangle$ at $\theta=0$ to $-|B_k\rangle$ at $\theta=\pi$; reinstating $\epsilon_k |S_k\rangle\langle S_k|$ shifts the splitting by at most $|\epsilon_k|$ while leaving the decoupled endpoint eigenstates unchanged. In the adiabatic limit, every occupied system orbital transfers its particle to its bath partner while empty pairs stay empty. By linearity, every initial Fock configuration---and hence any coherent or mixed input $\rho_S(0)$---is mapped to the system vacuum $|\mathrm{vac}\rangle_S$ with all initial particles and entropy moved into the bath.

\item[(ii)] \textit{Reset the bath.} Keeping the layers decoupled ($A=0$) at $\omega = -2r_1$, we reset the bath once to its fully occupied state $|\mathrm{full}\rangle_B = \prod_{j=1}^{L} b_j^\dagger |\mathrm{vac}\rangle_B$. Because $\prod_{j=1}^{L} b_j^\dagger |\mathrm{vac}\rangle_B = (\det U^*)\prod_{k=1}^{L} a_k^\dagger |\mathrm{vac}\rangle_B$ differs from the eigenmode fully filled state only by a global phase ($|\det U^*|=1$), this real-space reset populates every bath partner mode $a_k$ without requiring knowledge of $U$. In the ideal evacuation limit, the joint state becomes $|\Psi_2(0)\rangle = |\mathrm{vac}\rangle_S|\mathrm{full}\rangle_B$, placing every orbital pair in $|B_k\rangle$ ($Q_k=1$). Still at $A=0$, we shift $\omega$ from $-2r_1$ to $E_f - 2r_2$, which preserves all occupations and can be omitted when the two endpoints coincide.

\item[(iii)] \textit{Stage~II: Fill the system below $E_f$.} Starting from $|\mathrm{vac}\rangle_S|\mathrm{full}\rangle_B$, we sweep $\theta$ again from $0$ to $\pi$ along the return path
\begin{equation}
\omega_2(\theta) = E_f - r_2(1 + \cos\theta), \qquad A_2(\theta) = \frac{r_2}{2}\sin\theta, \qquad r_2 \ge \Lambda + |E_f|.
\label{eq:S_path2}
\end{equation}
At $\theta=0$, the bath energy starts at $\omega_2(0) = E_f - 2r_2 \le -2\Lambda - |E_f| < -\Lambda \le \epsilon_k$, so every pair begins in its lower eigenstate $|B_k\rangle$. Along the path~\eqref{eq:S_path2}, the squared instantaneous splitting of pair $k$ simplifies to
\begin{align}
D_{2,k}^2(\theta) &= \left[r_2(1+\cos\theta) + (\epsilon_k - E_f)\right]^2 + r_2^2\sin^2\theta \nonumber \\
&= (\epsilon_k - E_f)^2 + 2r_2(r_2 + \epsilon_k - E_f)(1 + \cos\theta).
\label{eq:S_D2}
\end{align}
Since $r_2 \ge \Lambda + |E_f| \ge |\epsilon_k| + |E_f| \ge |E_f - \epsilon_k|$, the coefficient $r_2 + \epsilon_k - E_f$ is nonnegative for every $k$. Thus $D_{2,k}(\theta)$ decreases monotonically on $[0,\pi]$ and attains its exact minimum at the endpoint $\theta=\pi$:
\begin{equation}
\min_{\theta\in[0,\pi]} D_{2,k}(\theta) = |\epsilon_k - E_f| \ge \delta_f \ge \Delta.
\label{eq:S_Delta2}
\end{equation}
At $\theta = \pi$, where $A_2(\pi)=0$ and $\omega_2(\pi)=E_f$, the lower eigenstate is $|S_k\rangle$ for $\epsilon_k < E_f$ (having traversed an avoided crossing) and $|B_k\rangle$ for $\epsilon_k > E_f$ (having stopped before resonance). Tracing out the bath in the adiabatic limit therefore leaves the system in the target Fermi sea $|\mathrm{FS}(E_f)\rangle$ of Eq.~\eqref{eq:S_target}.
\end{enumerate}

In particular, fixing the canonical control radii $r_1 = \Lambda$ and $r_2 = 2\Lambda$ satisfies $2r_1 > \Lambda$ and $r_2 \ge \Lambda + |E_f|$ for every $E_f \in [-\Lambda,\Lambda]$, yielding uniform, $L$-independent gap lower bounds $\Delta_1 \ge \Lambda$ and $\Delta_2 \equiv \delta_f \ge \Delta$ with $L$-independent control amplitudes.

\section{Finite-Time Preparation}
\label{sec:finite_time}

In this section, we derive a uniform single-orbital adiabatic error bound for the decoupled two-level dynamics~\eqref{eq:S_hk} driven by the standard Gevrey-2 ($\nu=1$) switching schedule.

\subsection{Dimensionless two-level Hamiltonian and Gevrey-2 properties}

In dimensionless time $s = t/T_i \in [0,1]$ and rescaled duration $\tau = r_i T_i$, each singly occupied orbital pair in Eq.~\eqref{eq:S_hk} evolves under
\begin{equation}
i\partial_s U(s) = \tau H(s) U(s), \qquad U(0) = I
\label{eq:S_schrodinger}
\end{equation}
(up to an irrelevant overall energy shift $E_f I$ in Stage~II), where $H(s) = F(\theta(s))$ takes the dimensionless form
\begin{equation}
F(\theta) =
\begin{cases}
\begin{pmatrix}
\epsilon_k / r_1 & \sin\theta \\
\sin\theta & 2\cos\theta
\end{pmatrix}
& \text{(Stage~I, Eq.~\eqref{eq:S_path1})}, \\[1.2em]
\begin{pmatrix}
(\epsilon_k - E_f) / r_2 & \tfrac{1}{2}\sin\theta \\
\tfrac{1}{2}\sin\theta & -(1+\cos\theta)
\end{pmatrix}
& \text{(Stage~II, Eq.~\eqref{eq:S_path2})}.
\end{cases}
\label{eq:S_dimless_H}
\end{equation}
Write $H(s) = E_-(s)P_0(s) + E_+(s)Q_0(s)$, where $P_0(s)$ projects onto the instantaneous lower eigenstate and $Q_0(s) = I - P_0(s)$. From Eqs.~\eqref{eq:S_Delta1} and~\eqref{eq:S_Delta2}, the dimensionless energy splitting $D(s) = E_+(s) - E_-(s) = D_{i,k}(\theta(s))/r_i$ satisfies a uniform lower bound $D(s) \ge \gamma > 0$ on $[0,1]$ with $\gamma \in (0,1]$ (specifically, $\gamma_1 = \min(1, \Delta_1/r_1)$ in Stage~I and $\gamma_2 = \delta_f / r_2$ in Stage~II).

We parameterize both sweeps as $\theta(s) = \pi F_1(s)$ using the explicit endpoint-flat Gevrey-2 ($\nu=1$) switching schedule
\begin{equation}
F_1(s) = \frac{\int_0^s \varphi_1(x)\,dx}{\int_0^1 \varphi_1(x)\,dx}, \qquad
\varphi_1(x) = \exp\!\left(-\frac{1}{4x(1-x)}\right) \quad (0 < x < 1),
\label{eq:S_F1}
\end{equation}
with $\varphi_1(0) = \varphi_1(1) = 0$. It is a standard result that $F_1$ belongs to the Gevrey class $G^2([0,1])$ with all positive-order derivatives vanishing at both endpoints~\cite{Elgart2012,Ge2016Gevrey}: $F_1^{(m)}(0) = F_1^{(m)}(1) = 0$ for all $m \ge 1$, and there exist absolute constants $A_1, B_1 > 0$ such that
\begin{equation}
\sup_{s\in[0,1]} |\theta^{(m)}(s)| \le A_1 B_1^m (m!)^2 \qquad (m \ge 0).
\label{eq:S_theta_gevrey2}
\end{equation}

We next verify that the composite Hamiltonian $H(s) = F(\theta(s))$ satisfies uniform Gevrey-2 bounds independent of the orbital index $k$ and system size $L$. Under $2r_1 > \Lambda$ (Stage~I) and $r_2 \ge \Lambda + |E_f|$ (Stage~II), we have $|\epsilon_k/r_1| < 2$ and $|(\epsilon_k - E_f)/r_2| \le 1$, which implies $\|F(\theta)\| \le 3$ uniformly in $\theta \in [0,\pi]$ and in $k$. Moreover, for every $m \ge 1$, the constant diagonal entry drops out upon differentiation, leaving a pure trigonometric matrix whose spectral norm obeys $\|F^{(m)}(\theta)\| \le 2$ (Stage~I) and $\|F^{(m)}(\theta)\| \le 1$ (Stage~II) independently of $k$ and $L$. Since Gevrey classes are closed under composition with analytic functions~\cite{Elgart2012,Ge2016Gevrey}, $H(s) = F(\theta(s))$ inherits both endpoint flatness,
\begin{equation}
H^{(m)}(0) = H^{(m)}(1) = 0 \qquad (m \ge 1),
\label{eq:S_H_flat}
\end{equation}
and uniform Gevrey-2 derivative bounds
\begin{equation}
\sup_{s\in[0,1]} \|H^{(m)}(s)\| \le C_H \tilde{B}_1^m (m!)^2 \qquad (m \ge 0),
\label{eq:S_H_gevrey2}
\end{equation}
where $C_H, \tilde{B}_1 > 0$ are absolute constants independent of $k$, $L$, and $\gamma$.

\subsection{Superadiabatic expansion and single-orbital error bound}
To obtain a stretched-exponential bound on the diabatic transition probability, we apply Nenciu's superadiabatic projector expansion~\cite{Nenciu1993,Elgart2012,Ge2016Gevrey}. For any truncation order $N \ge 1$, define
\begin{equation}
P^{(N)}(s) = \sum_{n=0}^{N} \tau^{-n} P_n(s),
\label{eq:S_P_expansion}
\end{equation}
starting from the instantaneous lower-branch projector $P_0(s)$. The higher-order Hermitian corrections $P_n(s)$ ($n \ge 1$) are uniquely determined recursively by splitting $P_n = P_n^{\mathrm{OD}} + P_n^{\mathrm{D}}$ into off-diagonal and diagonal parts with respect to $\{P_0, Q_0\}$: the off-diagonal part solves the Heisenberg equation $[H, P_n^{\mathrm{OD}}] = i P_{n-1}'$, which for a two-level system has the explicit closed form
\begin{equation}
P_n^{\mathrm{OD}}(s) = -\frac{i}{D(s)}\big[P_0(s),\, P_{n-1}'(s)\big],
\label{eq:S_Pn_OD}
\end{equation}
while the diagonal part enforces perturbative idempotency, $\sum_{j=0}^{n} P_j P_{n-j} = P_n$, giving
\begin{equation}
P_n^{\mathrm{D}}(s) = \big(Q_0(s) - P_0(s)\big)\sum_{j=1}^{n-1} P_j(s) P_{n-j}(s)
\qquad (P_1^{\mathrm{D}} = 0).
\label{eq:S_Pn_D}
\end{equation}
As established in Refs.~\cite{Nenciu1993,Elgart2012}, this recursion automatically ensures that $P_{n-1}'$ is purely off-diagonal at every order, so $[H, P_n] = i P_{n-1}'$ holds exactly for all $1 \le n \le N$.

Two consequences follow immediately. First, by endpoint flatness~\eqref{eq:S_H_flat}, all positive-order derivatives of $P_0(s)$ and $D(s)$ vanish at $s \in \{0,1\}$, which implies $P_n(0) = P_n(1) = 0$ for all $n \ge 1$; hence the truncated operator matches $P_0$ exactly at both endpoints:
\begin{equation}
P^{(N)}(0) = P_0(0), \qquad P^{(N)}(1) = P_0(1).
\label{eq:S_PN_endpoints}
\end{equation}
Second, in the Heisenberg picture of Eq.~\eqref{eq:S_schrodinger}, the relations $[H, P_0] = 0$ and $i[H, P_n] = -P_{n-1}'$ ($1 \le n \le N$) cause all lower-order terms to telescope identically:
\begin{equation}
\frac{d}{ds}\!\left[U(s)^\dagger P^{(N)}(s) U(s)\right]
= U(s)^\dagger\Big(\partial_s P^{(N)}(s) + i\tau[H(s), P^{(N)}(s)]\Big)U(s)
= \tau^{-N} U(s)^\dagger P_N'(s) U(s).
\end{equation}
Integrating over $s \in [0,1]$ using Eq.~\eqref{eq:S_PN_endpoints} gives $U(1)^\dagger P_0(1) U(1) - P_0(0) = \tau^{-N}\int_0^1 U(s)^\dagger P_N'(s) U(s)\,ds$. Consequently, for any normalized initial lower eigenstate $|\psi(0)\rangle \in \mathrm{Ran}\,P_0(0)$, writing $(I - P_0(1))U(1)|\psi(0)\rangle = (I - P_0(1))[U(1)P_0(0) - P_0(1)U(1)]|\psi(0)\rangle$ yields
\begin{equation}
\|(I - P_0(1)) U(1) |\psi(0)\rangle\|_2
\le \|U(1)P_0(0) - P_0(1)U(1)\|
\le \tau^{-N} \sup_{s\in[0,1]} \|P_N'(s)\|.
\label{eq:S_remainder}
\end{equation}

Under the uniform Gevrey-2 derivative bound~\eqref{eq:S_H_gevrey2} and uniform spectral-gap lower bound $D(s) \ge \gamma \in (0,1]$, the recursive derivative estimates of the Gevrey adiabatic theorem~\cite{Nenciu1993,Elgart2012,Ge2016Gevrey} imply that the superadiabatic remainder obeys
\begin{equation}
\sup_{s\in[0,1]} \|P_N'(s)\| \le C_0 \left(\frac{B_0}{\gamma^3}\right)^N (N!)^2 \qquad (N \ge 1),
\label{eq:S_PN_prime_bound}
\end{equation}
where $C_0, B_0 > 0$ depend only on the uniform constants $(C_H, \tilde{B}_1)$ and are therefore independent of $k$, $L$, and $\gamma$. Substituting Eq.~\eqref{eq:S_PN_prime_bound} into Eq.~\eqref{eq:S_remainder} and using $N! \le N^N$ gives
\begin{equation}
\|(I - P_0(1)) U(1) |\psi(0)\rangle\|_2
\le C_0 \left(\frac{B_0 N^2}{\tau\gamma^3}\right)^N \qquad (N \ge 1).
\label{eq:S_trunc_bound}
\end{equation}
For $\tau\gamma^3 \ge e^2 B_0$, choosing the near-optimal truncation order $N = \lfloor e^{-1}(\tau\gamma^3/B_0)^{1/2} \rfloor \ge 1$ ensures $B_0 N^2/(\tau\gamma^3) \le e^{-2}$ and $N > e^{-1}(\tau\gamma^3/B_0)^{1/2} - 1$, yielding
\begin{equation}
\|(I - P_0(1)) U(1) |\psi(0)\rangle\|_2
\le C_0 e^2 \exp\!\left[-b_1(\tau\gamma^3)^{1/2}\right],
\qquad b_1 \equiv \frac{2}{e\sqrt{B_0}}.
\end{equation}
Squaring this amplitude and absorbing the small-$\tau\gamma^3$ regime ($\tau\gamma^3 < e^2 B_0$, where $p_k \le 1 < e^4 \exp[-2b_1(\tau\gamma^3)^{1/2}]$) into $C_1 \equiv e^4\max(1, C_0^2)$ establishes the uniform single-orbital Gevrey-2 bound
\begin{equation}
p_k = \|(I - P_0(1)) U(1) |\psi(0)\rangle\|_2^2
\le C_1 \exp\!\left[-2b_1(\tau\gamma^3)^{1/2}\right],
\label{eq:S_pk_gevrey2}
\end{equation}
valid for all $\tau > 0$ and $\gamma \in (0,1]$, with constants $C_1, b_1 > 0$ independent of the orbital index $k$, the system size $L$, and the gap $\gamma$.
\section{Global Error and Runtime}
\label{sec:global_error}

We now apply the uniform single-orbital Gevrey-2 bound~\eqref{eq:S_pk_gevrey2} to both coherent sweeps, incorporate the finite duration of the intermediate bath reset, and establish the global $O(\log^2(L/\varepsilon))$ preparation-time guarantee for an arbitrary initial system state $\rho_S(0)$.

\subsection{Stage~I: Finite-time evacuation}

In the first sweep, the bath starts in its vacuum $|\mathrm{vac}\rangle_B$, while the initial system state $\rho_S(0)$ may be mixed and may carry arbitrary correlations across orbitals. Along the Stage~I path~\eqref{eq:S_path1} with $2r_1 > \Lambda$, the lower eigenstate of pair $k$ starts in $|S_k\rangle$ at $\theta = 0$ and ends in $|B_k\rangle$ at $\theta = \pi$. Let $U_{1,k}(T_1)$ be the two-level propagator of pair $k$. For a particle initially in $|S_k\rangle$, the probability of failing to leave the system is
\begin{equation}
p_{1,k} = |\langle S_k | U_{1,k}(T_1) | S_k \rangle|^2,
\label{eq:S_p1k}
\end{equation}
which is precisely the probability of exciting out of the lower eigenbranch at $s = 1$. Measuring energies in units of $r_1$ gives $\tau_1 = r_1 T_1$ and, by Eq.~\eqref{eq:S_Delta1}, the uniform dimensionless gap lower bound $\gamma_1 \equiv \min(1, \Delta_1/r_1) \in (0,1]$ (with $\gamma_1 = 1$ for the canonical choice $r_1 = \Lambda$). Applying Eq.~\eqref{eq:S_pk_gevrey2} yields
\begin{equation}
p_1 \equiv \max_{k} p_{1,k} \le C_1 \exp\!\left[-2b_1 (r_1 T_1 \gamma_1^3)^{1/2}\right].
\label{eq:S_p1_bound}
\end{equation}

To lift this single-orbital bound to an arbitrary many-body input $\rho_S(0)$, consider the eigenmode occupation $n_k^S = d_k^\dagger d_k$. Because distinct pairs commute and the bath is initially empty, the Heisenberg-evolved operator $U_1(T_1)^\dagger d_k U_1(T_1)$ is a linear combination of $d_k$ and $a_k$ with coefficient $\langle S_k | U_{1,k}(T_1) | S_k \rangle$ on $d_k$; all terms containing $a_k$ or $a_k^\dagger$ vanish on $|\mathrm{vac}\rangle_B$. Hence
\begin{equation}
\langle n_k^S \rangle_{\mathrm{out}} = p_{1,k} \langle n_k^S \rangle_{\mathrm{in}},
\qquad
\langle \hat{N}_S \rangle_{\mathrm{out}} = \sum_{k=1}^{L} p_{1,k}\langle n_k^S \rangle_{\mathrm{in}} \le L p_1,
\label{eq:S_NS_out}
\end{equation}
regardless of any initial correlations or coherences in $\rho_S(0)$. Let $\rho_S^{(1)}$ be the reduced system state after Stage~I and $\rho_{\mathrm{vac}} = |\mathrm{vac}\rangle_S\langle\mathrm{vac}|_S$. Since every nonvacuum Fock state contains at least one particle, $I_S - \rho_{\mathrm{vac}} \le \hat{N}_S$, and the Fuchs--van~de~Graaf inequality for a pure target state~\cite{FuchsVanDeGraaf1999} gives
\begin{equation}
D\!\left(\rho_S^{(1)}, \rho_{\mathrm{vac}}\right)
\le \sqrt{1 - \mathrm{Tr}\!\left(\rho_{\mathrm{vac}} \rho_S^{(1)}\right)}
\le \sqrt{\langle \hat{N}_S \rangle_{\mathrm{out}}}
\le \sqrt{L p_1},
\label{eq:S_stage1_error}
\end{equation}
where $D(\rho,\sigma) = \frac{1}{2}\|\rho - \sigma\|_1$ denotes the trace distance. Requiring $D(\rho_S^{(1)}, \rho_{\mathrm{vac}}) \le \varepsilon_1$ ($0 < \varepsilon_1 < 1$) therefore reduces to $p_1 \le \varepsilon_1^2 / L$. By Eq.~\eqref{eq:S_p1_bound}, a sufficient Stage~I duration is
\begin{equation}
T_1 \ge \frac{1}{r_1 \gamma_1^3 (2b_1)^2} \left[\log\!\left(\frac{C_1 L}{\varepsilon_1^2}\right)\right]^2,
\label{eq:S_T1_gevrey2}
\end{equation}
which simplifies to $T_1 \ge \frac{1}{\Lambda (2b_1)^2}[\log(C_1 L / \varepsilon_1^2)]^2$ for $r_1 = \Lambda$.

\subsection{Stage~II: Finite-time filling}
Next, consider Stage~II starting from the ideal post-reset product state $|\Psi_2(0)\rangle = |\mathrm{vac}\rangle_S |\mathrm{full}\rangle_B$, in which every orbital pair begins in its lower eigenstate $|B_k\rangle$ at $\theta = 0$ under $r_2 \ge \Lambda + |E_f|$. By Eq.~\eqref{eq:S_Delta2}, the dimensionless gap satisfies the uniform lower bound $\gamma_2 = \delta_f / r_2 \in (0,1]$ (with $\delta_f = \min_k |\epsilon_k - E_f| \ge \Delta$). At $\theta = \pi$, where $A_2(\pi) = 0$ and $\omega_2(\pi) = E_f$, the lower eigenbranch $|-,k;\pi\rangle$ has system occupation $1$ for $\epsilon_k < E_f$ and $0$ for $\epsilon_k > E_f$. Denoting $P_{-,k} = |-,k;\pi\rangle\langle -,k;\pi|$, applying Eq.~\eqref{eq:S_pk_gevrey2} with $\tau_2 = r_2 T_2$ and $\gamma = \gamma_2$ bounds the misfilling probability $p_{2,k}$ of orbital $k$ by
\begin{equation}
p_{2,k} = \|(I - P_{-,k})|\psi_k(1)\rangle\|_2^2
\le p_2 \equiv \max_{k} p_{2,k}
\le C_1 \exp\!\left[-2b_1 (r_2 T_2 \gamma_2^3)^{1/2}\right].
\label{eq:S_p2_bound}
\end{equation}

Because distinct orbital pairs evolve independently from a product state and the bath occupation states $|0\rangle_B$ and $|1\rangle_B$ of each partner mode $a_k$ are orthogonal, tracing out the bath produces a reduced system state $\rho_S^{(2)}$ that is strictly diagonal in the eigenmode occupation basis, sharing the same eigenbasis as the target Fermi-sea projector $P_f$ of Eq.~\eqref{eq:S_target}. The probability of obtaining the exact target occupation across all $L$ orbitals is $\prod_{k=1}^{L}(1 - p_{2,k})$, so
\begin{equation}
D\!\left(\rho_S^{(2)}, P_f\right)
= 1 - \prod_{k=1}^{L}(1 - p_{2,k})
\le \sum_{k=1}^{L} p_{2,k}
\le L p_2
\le L C_1 \exp\!\left[-2b_1 (r_2 T_2 \gamma_2^3)^{1/2}\right],
\label{eq:S_stage2_error}
\end{equation}
where we used $1 - \prod_{k=1}^{L}(1 - p_{2,k}) \le \sum_{k=1}^{L} p_{2,k}$ for $p_{2,k} \in [0,1]$. Requiring $D(\rho_S^{(2)}, P_f) \le \varepsilon_2$ ($0 < \varepsilon_2 < 1$) reduces to $p_2 \le \varepsilon_2 / L$. Substituting $\gamma_2 = \delta_f / r_2$ into Eq.~\eqref{eq:S_p2_bound} gives the sufficient Stage~II duration
\begin{equation}
T_2 \ge \frac{r_2^2}{\delta_f^3 (2b_1)^2} \left[\log\!\left(\frac{C_1 L}{\varepsilon_2}\right)\right]^2.
\label{eq:S_T2_gevrey2}
\end{equation}
For the canonical choice $r_2 = 2\Lambda$ and $\delta_f \ge \Delta$, the prefactor is bounded above by $4\Lambda^2 / [\Delta^3 (2b_1)^2] = O(\Lambda^2/\Delta^3)$.

\subsection{Reset the bath}
To account explicitly for the duration and finite-time error of the intermediate bath reset, we keep the layers decoupled ($A = 0$) and inject particles independently into all bath sites in parallel. We model this dissipative loading by local Lindblad jump operators $\sqrt{\Gamma}\,b_j^\dagger$ ($j = 1,\dots,L$) with a size-independent injection rate $\Gamma > 0$ per site and no particle loss~\cite{Coppola2023Wigner}.

Let $N_h = \sum_{j=1}^{L}(1 - b_j^\dagger b_j)$ be the total number of holes in the bath and $P_F = |\mathrm{full}\rangle_B\langle\mathrm{full}|_B$ the projector onto the fully occupied bath state. Since $A = 0$, the free Hamiltonian commutes with $N_h$, while each bath hole is filled independently at rate $\Gamma$, yielding $d\langle N_h \rangle/dt = -\Gamma \langle N_h \rangle$. Because every bath occupation configuration other than $|\mathrm{full}\rangle_B$ contains at least one hole, $I_B - P_F \le N_h$, so the probability that the bath still contains a hole at reset time $t$ obeys
\begin{equation}
q(t) \equiv 1 - \mathrm{Tr}\!\left[P_F \rho_B(t)\right]
\le \langle N_h(t) \rangle
= e^{-\Gamma t} \langle N_h(0) \rangle
\le L e^{-\Gamma t}.
\label{eq:S_reset_q}
\end{equation}
A related logarithmic cutoff time scale for parallel amplitude damping was established in Ref.~\cite{Kastoryano2012Cutoff}.

Because Stage~I can leave the system correlated with the bath, we bound the reset error on their joint state $\rho_{SB}(t)$. Writing $\rho = \rho_{SB}(t)$ and $P = I_S \otimes P_F$, the gentle measurement inequality gives $\frac{1}{2}\|\rho - P\rho P\|_1 \le \sqrt{q(t)}$. Moreover, $P\rho P = \sigma_S \otimes P_F$, where $\sigma_S = \mathrm{Tr}_B[P\rho]$ satisfies $\rho_S(t) - \sigma_S \ge 0$ and $\mathrm{Tr}[\rho_S(t) - \sigma_S] = q(t)$. By the triangle inequality,
\begin{equation}
D\!\left(\rho_{SB}(t),\, \rho_S(t) \otimes P_F\right)
\le \frac{1}{2}\|\rho - P\rho P\|_1 + \frac{1}{2}\|\sigma_S - \rho_S(t)\|_1
\le \sqrt{q(t)} + \frac{1}{2}q(t)
\le 2\sqrt{L e^{-\Gamma t}},
\label{eq:S_reset_dist}
\end{equation}
where we used $q(t) \le \sqrt{q(t)}$ for $q(t) \in [0,1]$. Thus, a joint reset error of at most $\varepsilon_{\mathrm{r}} \in (0,1)$ is guaranteed by choosing
\begin{equation}
T_{\mathrm{reset}} = \frac{1}{\Gamma} \log\!\left(\frac{4L}{\varepsilon_{\mathrm{r}}^2}\right).
\label{eq:S_Treset}
\end{equation}

\subsection{Global error composition and \texorpdfstring{$\log^2$}{log\unichar{178}} runtime theorem}

We now combine the errors of Stage~I, the intermediate bath reset, and Stage~II for an arbitrary initial state $\rho_S(0)$. Let $\mathcal{E}_2(\rho_{SB}) \equiv \mathrm{Tr}_B\!\left[U_2(T_2)\rho_{SB}U_2(T_2)^\dagger\right]$ denote the completely positive trace-preserving (CPTP) channel comprising the Stage~II unitary evolution and the final partial trace over the bath, so that $\rho_S^{\mathrm{out}} = \mathcal{E}_2(\rho_{SB}(T_{\mathrm{reset}}))$ and $\rho_S^{(2)} = \mathcal{E}_2(\rho_{\mathrm{vac}} \otimes P_F)$. During the decoupled reset ($A = 0$), free system evolution under $H_S$ leaves $|\mathrm{vac}\rangle_S$ invariant, hence $D(\rho_S(T_{\mathrm{reset}}), \rho_{\mathrm{vac}}) = D(\rho_S^{(1)}, \rho_{\mathrm{vac}})$. By contractivity of trace distance under CPTP maps and the triangle inequality,
\begin{align}
D\!\left(\rho_S^{\mathrm{out}}, P_f\right)
&\le D\!\left(\mathcal{E}_2(\rho_{SB}(T_{\mathrm{reset}})),\, \mathcal{E}_2(\rho_S(T_{\mathrm{reset}}) \otimes P_F)\right)
  + D\!\left(\mathcal{E}_2(\rho_S(T_{\mathrm{reset}}) \otimes P_F),\, \mathcal{E}_2(\rho_{\mathrm{vac}} \otimes P_F)\right)
  + D\!\left(\rho_S^{(2)}, P_f\right) \nonumber \\
&\le D\!\left(\rho_{SB}(T_{\mathrm{reset}}),\, \rho_S(T_{\mathrm{reset}}) \otimes P_F\right)
  + D\!\left(\rho_S^{(1)}, \rho_{\mathrm{vac}}\right)
  + D\!\left(\rho_S^{(2)}, P_f\right) \nonumber \\
&\le \varepsilon_{\mathrm{r}} + \sqrt{L p_1} + L p_2.
\label{eq:S_total_error}
\end{align}
Notice that Eq.~\eqref{eq:S_total_error} holds for any switching schedule; in particular, in the ideal-reset limit ($\varepsilon_{\mathrm{r}} = 0$), it directly yields Eq.~\eqref{eq6} of the main text, $D(\rho_S^{\mathrm{out}}, P_f) \le \sqrt{L p_1} + L p_2$.

Combining Eqs.~\eqref{eq:S_T1_gevrey2}, \eqref{eq:S_T2_gevrey2}, \eqref{eq:S_Treset}, and~\eqref{eq:S_total_error} yields our main finite-time preparation theorem for the Gevrey-2 schedule:

\medskip
\noindent\textbf{Theorem~S1 (Gevrey-2 global preparation runtime).} \textit{Let $h$ be an $L\times L$ Hermitian single-particle Hamiltonian with $\|h\| \le \Lambda$, and let $E_f \in [-\Lambda,\Lambda]$ satisfy $\min_k |\epsilon_k - E_f| \ge \Delta > 0$. Execute the two-stage protocol of Sec.~\ref{sec:model_protocol} with $r_1 = \Lambda$, $r_2 = 2\Lambda$, and the Gevrey-2 switching schedule~\eqref{eq:S_F1}. For any target global trace-distance error $\varepsilon \in (0,1)$ and any initial system state $\rho_S(0)$:}
\begin{enumerate}
\item[(a)] \textit{With an ideal intermediate bath reset ($\varepsilon_{\mathrm{r}} = 0$), setting $\varepsilon_1 = \varepsilon_2 = \varepsilon/2$ guarantees $\sup_{\rho_S(0)} D(\rho_S^{\mathrm{out}}, P_f) \le \varepsilon$ in total coherent evolution time}
\begin{equation}
T_1 + T_2
= \frac{1}{\Lambda (2b_1)^2}\left[\log\!\left(\frac{4 C_1 L}{\varepsilon^2}\right)\right]^2
+ \frac{4\Lambda^2}{\Delta^3 (2b_1)^2}\left[\log\!\left(\frac{2 C_1 L}{\varepsilon}\right)\right]^2
= O\!\left(\log^2\!\frac{L}{\varepsilon}\right).
\label{eq:S_main_log2_coh}
\end{equation}
\item[(b)] \textit{With a finite-time parallel bath reset at site rate $\Gamma > 0$, setting $\varepsilon_1 = \varepsilon_2 = \varepsilon_{\mathrm{r}} = \varepsilon/3$ guarantees $\sup_{\rho_S(0)} D(\rho_S^{\mathrm{out}}, P_f) \le \varepsilon$ with $T_{\mathrm{reset}} = \Gamma^{-1}\log(36 L/\varepsilon^2) = O(\Gamma^{-1}\log(L/\varepsilon))$ and total preparation time}
\begin{equation}
T_1 + T_{\mathrm{reset}} + T_2 = O\!\left(\log^2\!\frac{L}{\varepsilon}\right),
\label{eq:S_main_log2_tot}
\end{equation}
\textit{for $L$-independent $\Lambda$, $\Delta$, and $\Gamma$.}
\end{enumerate}

\section{Generalized Gevrey Schedules}
\label{sec:generalized_gevrey}

We now extend the Gevrey-2 ($\nu=1$) analysis of Secs.~\ref{sec:finite_time} and~\ref{sec:global_error} to the full family of endpoint-flat Gevrey-$(1+\nu)$ switching schedules ($\nu > 0$), establishing Eq.~(1) of the main text and analyzing the finite-time trade-off governing the optimal choice of $\nu$.

\subsection{Extension to Gevrey-\texorpdfstring{$(1+\nu)$}{(1+\unichar{957})} schedules}

For any fixed $\nu > 0$, we replace Eq.~\eqref{eq:S_F1} by the generalized endpoint-flat Gevrey-$(1+\nu)$ switching schedule $\theta(s) = \pi F_\nu(s)$, where
\begin{equation}
F_\nu(s) = \frac{\int_0^s \varphi_\nu(x)\,dx}{\int_0^1 \varphi_\nu(x)\,dx}, \qquad
\varphi_\nu(x) = \exp\!\left(-[4x(1-x)]^{-1/\nu}\right) \quad (0 < x < 1),
\label{eq:S_Fnu}
\end{equation}
with $\varphi_\nu(0) = \varphi_\nu(1) = 0$. Setting $\nu = 1$ recovers the Gevrey-2 schedule~\eqref{eq:S_F1}, while the normalization factor $4$ fixes $4x(1-x) = 1$ at the midpoint $x = 1/2$, preventing doubly exponential collapse of $\int_0^1 \varphi_\nu(x)\,dx$ as $\nu \to 0^+$.

For every fixed $\nu > 0$, $F_\nu$ belongs to the Gevrey class $G^{1+\nu}([0,1])$ with all positive-order derivatives vanishing at both endpoints~\cite{Elgart2012,Ge2016Gevrey}: $F_\nu^{(m)}(0) = F_\nu^{(m)}(1) = 0$ ($m \ge 1$) and $\sup_{s\in[0,1]}|\theta^{(m)}(s)| \le A_\nu B_\nu^m (m!)^{1+\nu}$ ($m \ge 0$) for constants $A_\nu, B_\nu > 0$ depending only on $\nu$. Because the dimensionless control matrices $F(\theta)$ in Eq.~\eqref{eq:S_dimless_H} are unchanged and have $k$- and $L$-independent derivative bounds, closure of $G^{1+\nu}$ under composition with analytic functions~\cite{Elgart2012,Ge2016Gevrey} ensures that $H(s) = F(\theta(s))$ satisfies endpoint flatness $H^{(m)}(0) = H^{(m)}(1) = 0$ ($m \ge 1$) and the uniform Gevrey-$(1+\nu)$ bound
\begin{equation}
\sup_{s\in[0,1]} \|H^{(m)}(s)\| \le C_H \tilde{B}_\nu^m (m!)^{1+\nu} \qquad (m \ge 0),
\label{eq:S_H_gevreynu}
\end{equation}
with $C_H, \tilde{B}_\nu > 0$ depending only on $\nu$ and independent of $k$, $L$, and $\gamma$.

The superadiabatic expansion~\eqref{eq:S_P_expansion}--\eqref{eq:S_remainder} holds identically, while the recursive derivative estimates of the Gevrey adiabatic theorem~\cite{Nenciu1993,Elgart2012,Ge2016Gevrey} replace $(N!)^2$ in Eq.~\eqref{eq:S_PN_prime_bound} by $(N!)^{1+\nu}$:
\begin{equation}
\sup_{s\in[0,1]} \|P_N'(s)\| \le C_{0,\nu} \left(\frac{B_{0,\nu}}{\gamma^3}\right)^N (N!)^{1+\nu} \qquad (N \ge 1),
\label{eq:S_PN_prime_nu}
\end{equation}
with constants $C_{0,\nu}, B_{0,\nu} > 0$ depending only on $\nu$. Substituting Eq.~\eqref{eq:S_PN_prime_nu} into Eq.~\eqref{eq:S_remainder} and using $N! \le N^N$ yields
\begin{equation}
\|(I - P_0(1)) U(1) |\psi(0)\rangle\|_2
\le C_{0,\nu} \left(\frac{B_{0,\nu} N^{1+\nu}}{\tau\gamma^3}\right)^N \qquad (N \ge 1).
\end{equation}
For $\tau\gamma^3 \ge e^{1+\nu} B_{0,\nu}$, choosing the near-optimal truncation order $N = \lfloor e^{-1}(\tau\gamma^3/B_{0,\nu})^{\frac{1}{1+\nu}} \rfloor \ge 1$ ensures $B_{0,\nu} N^{1+\nu}/(\tau\gamma^3) \le e^{-(1+\nu)}$ and $N > e^{-1}(\tau\gamma^3/B_{0,\nu})^{\frac{1}{1+\nu}} - 1$, giving
\begin{equation}
\|(I - P_0(1)) U(1) |\psi(0)\rangle\|_2
\le C_{0,\nu} e^{1+\nu} \exp\!\left[-b_\nu (\tau\gamma^3)^{\frac{1}{1+\nu}}\right],
\qquad
b_\nu \equiv \frac{1+\nu}{e\, B_{0,\nu}^{\frac{1}{1+\nu}}}.
\end{equation}
Squaring this amplitude and absorbing the small-$\tau\gamma^3$ regime ($\tau\gamma^3 < e^{1+\nu} B_{0,\nu}$, where $p_k \le 1 < e^{2(1+\nu)}\exp[-2b_\nu(\tau\gamma^3)^{\frac{1}{1+\nu}}]$) into $C_\nu \equiv e^{2(1+\nu)}\max(1, C_{0,\nu}^2)$ gives the uniform single-orbital Gevrey-$(1+\nu)$ bound
\begin{equation}
p_k = \|(I - P_0(1)) U(1) |\psi(0)\rangle\|_2^2
\le C_\nu \exp\!\left[-2b_\nu (\tau\gamma^3)^{\frac{1}{1+\nu}}\right],
\label{eq:S_pk_gevreynu}
\end{equation}
valid for all $\tau > 0$ and $\gamma \in (0,1]$, with $C_\nu, b_\nu > 0$ depending only on $\nu$ and independent of $k$, $L$, and $\gamma$.

Because the many-body error composition~\eqref{eq:S_total_error}, $D(\rho_S^{\mathrm{out}}, P_f) \le \varepsilon_{\mathrm{r}} + \sqrt{L p_1} + L p_2$, does not depend on the switching schedule, inverting Eq.~\eqref{eq:S_pk_gevreynu} at the tolerances $p_1 \le \varepsilon_1^2/L$ and $p_2 \le \varepsilon_2/L$ directly generalizes Eqs.~\eqref{eq:S_T1_gevrey2} and~\eqref{eq:S_T2_gevrey2} to
\begin{equation}
T_1 \ge \frac{1}{r_1 \gamma_1^3 (2b_\nu)^{1+\nu}} \left[\log\!\left(\frac{C_\nu L}{\varepsilon_1^2}\right)\right]^{1+\nu},
\qquad
T_2 \ge \frac{r_2^2}{\delta_f^3 (2b_\nu)^{1+\nu}} \left[\log\!\left(\frac{C_\nu L}{\varepsilon_2}\right)\right]^{1+\nu}.
\label{eq:S_T1_T2_nu}
\end{equation}
With the canonical radii $r_1 = \Lambda$ ($\gamma_1 = 1$) and $r_2 = 2\Lambda$ ($\delta_f \ge \Delta$), choosing $\varepsilon_1 = \varepsilon_2 = \varepsilon/2$ (ideal reset) establishes Eq.~(1) of the main text:
\begin{equation}
T_1 + T_2 = O\!\left([\log(L/\varepsilon)]^{1+\nu}\right)
\label{eq:S_coh_nu}
\end{equation}
for any fixed $\nu > 0$ and $L$-independent $(\Lambda, \Delta)$. Including the finite-duration bath reset~\eqref{eq:S_Treset} with $\varepsilon_1 = \varepsilon_2 = \varepsilon_{\mathrm{r}} = \varepsilon/3$ adds $T_{\mathrm{reset}} = O(\Gamma^{-1}\log(L/\varepsilon))$, which is asymptotically subleading for all $\nu > 0$ and preserves the total preparation time
\begin{equation}
T_1 + T_{\mathrm{reset}} + T_2 = O\!\left([\log(L/\varepsilon)]^{1+\nu}\right).
\label{eq:S_tot_nu}
\end{equation}

\subsection{Dependence on the Gevrey order and finite-time optimization}

\begin{figure}[t]
\centering
\includegraphics[width=0.58\columnwidth]{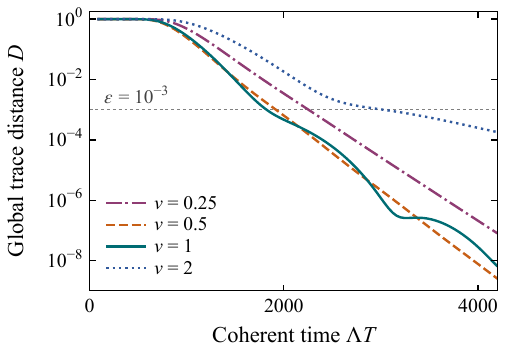}
\caption{Global trace distance $D(\rho_S^{\mathrm{out}}, P_f)$ versus total coherent time $\Lambda T$ ($T = T_1 + T_2$) for four values of the schedule parameter $\nu = 0.25, 0.5, 1, 2$ (corresponding to Gevrey orders $1+\nu = 1.25, 1.5, 2, 3$), supplementing Figs.~\ref{fig2}(c) and~\ref{fig2}(d) of the main text. The system is the periodic staggered chain at $L = 1024$ ($J = 1$, $E_f = u = 1.47$, $v = 0.32$, and $\Lambda = 4$), initialized in the maximally mixed state and driven along the control paths of Fig.~\ref{fig:protocol}(c) of the main text with $r_1 = \Lambda$, $r_2 = 2\Lambda$, $T_1 : T_2 = 1 : 6$, and one intermediate bath reset. The horizontal dotted line marks $D = \varepsilon = 10^{-3}$.}
\label{fig:S1}
\end{figure}

While Eq.~\eqref{eq:S_coh_nu} holds for every fixed $\nu > 0$, choosing the Gevrey order $1+\nu$ involves a trade-off between the asymptotic logarithmic exponent and the sweep-rate profile [Figs.~2(c) and~2(d) of the main text]. For the switching schedule~\eqref{eq:S_Fnu}, the normalized sweep rate reaches its maximum at the midpoint,
\begin{equation}
\max_{s\in[0,1]} F_\nu'(s) = F_\nu'(1/2) = \frac{e^{-1}}{\int_0^1 \varphi_\nu(x)\,dx}.
\label{eq:S_Fnu_peak}
\end{equation}
Substituting $x = \frac{1}{2} + \frac{\sqrt{\nu}}{2}w$ gives $[4x(1-x)]^{-1/\nu} = (1 - \nu w^2)^{-1/\nu} \to e^{w^2}$ as $\nu \to 0^+$. By dominated convergence, $\int_0^1 \varphi_\nu(x)\,dx \sim I_0\sqrt{\nu}$ with $I_0 = \int_0^\infty e^{-e^{w^2}}\,dw \approx 0.263$, whence
\begin{equation}
F_\nu'(1/2) \sim \frac{e^{-1}}{I_0}\,\nu^{-1/2} \approx 1.40\,\nu^{-1/2} \qquad (\nu \to 0^+).
\label{eq:S_Fnu_asymp}
\end{equation}
Thus, as $\nu \to 0^+$, the active evolution concentrates into a narrowing window of width $\Theta(\sqrt{\nu})$ around $s = 1/2$, and the peak angular speed $\pi F_\nu'(1/2)/T_i$ diverges at fixed sweep duration $T_i$. Consistent with this behavior, the prefactor $(2b_\nu)^{-(1+\nu)}$ multiplying the logarithmic power in Eq.~\eqref{eq:S_T1_T2_nu} diverges as $\nu \to 0^+$. In the opposite limit $\nu \to \infty$, $\varphi_\nu(x) \to e^{-1}$ pointwise on $(0,1)$, so $F_\nu'(s) \to 1$ in the interior: the schedule approaches the linear ramp $F_\infty(s) = s$ with increasingly steep endpoint boundary layers, while the asymptotic exponent $1+\nu$ grows linearly. Because the superadiabatic proof yields only upper bounds on the $\nu$-dependent constants $(C_\nu, b_\nu)$, determining the practical finite-size optimum requires direct numerical comparison.

Figure~\ref{fig:S1} shows the full $D(\Lambda T)$ decay curves for the gapped staggered chain at $L = 1024$, supplementing Figs.~2(c) and~2(d) of the main text. Because the maximally mixed initial state $\rho_S(0) = I/2^L$ factorizes in the single-particle eigenbasis, each orbital pair evolves independently under Eq.~\eqref{eq:S_hk}, allowing the exact global trace distance $D(\rho_S^{\mathrm{out}}, P_f)$ to be computed from $L$ decoupled two-level evolutions. Here the return sweep has a much smaller spectral gap ($\Delta = 0.08\Lambda$ vs.\ $\Delta_1 = \Lambda$ in Stage~I) and therefore dominates both the finite-time error and the optimal choice of $\nu$.

The curves in Fig.~\ref{fig:S1} directly exhibit the crossover behind the U-shaped threshold times in Fig.~2(d) of the main text. At moderate durations ($\Lambda T \lesssim 2000$), the Gevrey-2 schedule ($\nu = 1$) gives the fastest error suppression, whereas $\nu = 0.25$ lags behind due to its sharp midpoint speed peak and $\nu = 2$ decays more slowly due to its smaller stretched-exponential exponent $1/(1+\nu) = 1/3$. At longer times, however, the steeper asymptotic slope of smaller $\nu$ takes over: $\nu = 0.5$ crosses below $\nu = 1$ once $D$ falls below $\sim 10^{-4}$ and drops past $10^{-8}$ well before $\Lambda T = 4000$, while even $\nu = 0.25$ catches up to $\nu = 1$ around $D \sim 10^{-8}$. Weak non-monotonic ripples visible at $D \lesssim 10^{-6}$ arise from coherent interference between diabatic transition amplitudes in the two-level dynamics; accordingly, for the ten sampled values of $\nu$ shown in Fig.~2(d) of the main text ($\nu \in \{0.25, 0.35, 0.5, 0.75, 1, 1.25, 1.5, 2, 3, 4\}$), the threshold time $\Lambda T_\varepsilon$ is defined operationally as the last downward crossing of $D(\Lambda T) = \varepsilon$ resolved by the time scan. At $\varepsilon = 10^{-3}$, $\Lambda T_\varepsilon$ is minimized around $\nu = 1$ ($\Lambda T_\varepsilon \simeq 1848$, $1822$, and $1844$ for $\nu = 0.75$, $1$, and $1.25$, respectively, with less than a $2\%$ variation across these three choices), whereas tightening the target accuracy shifts the optimum progressively toward smaller $\nu$ (to $\nu = 0.75$ at $\varepsilon = 10^{-4}$, and toward $\nu \le 0.5$ at smaller $\varepsilon$ as seen in Fig.~\ref{fig:S1}).

\subsection{Effective temperature and thermal benchmark}

To provide a physical interpretation of the global
trace-distance error, we consider a grand-canonical
thermal state at chemical potential $E_f$,
\begin{equation}
    \rho_\beta =
    \frac{1}{Z_\beta}
    e^{-\beta(H_S-E_f\hat{N}_S)},
\end{equation}
where $\beta=1/(k_BT_{\rm th})$ and $Z_\beta$ is the
grand partition function. Since the system is
noninteracting, the thermal state factorizes in the
single-particle eigenbasis as
\begin{equation}
    \rho_\beta =
    \bigotimes_{k=1}^{L}
    \left[
        (1-f_k)|0\rangle_k\langle 0|
        +f_k|1\rangle_k\langle 1|
    \right],
\end{equation}
where
$f_k=[1+e^{\beta(\epsilon_k-E_f)}]^{-1}$
is the Fermi--Dirac occupation of orbital $k$.
The probability of an incorrect occupation relative
to the target Fermi sea is therefore
\begin{equation}
    q_k =
    \frac{1}{1+e^{\beta|\epsilon_k-E_f|}}.
\end{equation}

Since $\rho_\beta$ and the target Fermi-sea projector
$P_f$ are diagonal in the same occupation basis,
their trace distance equals the probability of at
least one incorrect occupation,
\begin{equation}
D(\rho_\beta,P_f)
    = 1-\operatorname{Tr}(\rho_\beta P_f) 
    = 1-\prod_{k=1}^{L}(1-q_k) 
    = 1-\prod_{k=1}^{L}
    \frac{1}{1+e^{-\beta|\epsilon_k-E_f|}}.
\label{eq:thermal_trace_distance}
\end{equation}
Using $\min_k|\epsilon_k-E_f|\geq\Delta>0$
and the union bound, we obtain
\begin{equation}
D(\rho_\beta,P_f)
    \leq \sum_{k=1}^{L}q_k 
    \leq \sum_{k=1}^{L}
    e^{-\beta|\epsilon_k-E_f|} 
    \leq Le^{-\beta\Delta}.
\end{equation}
Consequently, a sufficient condition for achieving
a global trace-distance error
$D(\rho_\beta,P_f)\leq\varepsilon$ is
\begin{equation}
    k_BT_{\rm th}
    \leq \frac{\Delta}{\ln(L/\varepsilon)}.
\label{eq:thermal_temperature_bound}
\end{equation}
Thus, for a size-independent gap, lowering the
temperature inversely logarithmically with system
size suffices to maintain a fixed global preparation
accuracy.

For a quantitative comparison, we define an effective
temperature $T_{\rm eff}$ by matching the global
trace distance of the thermal state to that of the
prepared state,
\begin{equation}
    D(\rho_{\beta_{\rm eff}},P_f)
    = D(\rho_S^{\rm out},P_f),
    \qquad
    \beta_{\rm eff}=\frac{1}{k_BT_{\rm eff}}.
\end{equation}
For the gapped chain in Fig.~\ref{fig2}(b) of the main text,
with $L=1024$, $v=0.32J$, and $E_f=u=1.47J$,
the Gevrey-2 schedule achieves
$D(\rho_S^{\rm out},P_f)\simeq8.0\times10^{-4}$
at $\Lambda T\simeq1.87\times10^3$.
Numerically solving
Eq.~\eqref{eq:thermal_trace_distance}
using the single-particle spectrum yields
\begin{equation}
    k_BT_{\rm eff}\simeq0.0295J.
\end{equation}
The higher temperature obtained from
Eq.~\eqref{eq:thermal_trace_distance} compared with
the sufficient bound in
Eq.~\eqref{eq:thermal_temperature_bound}
reflects the fact that most orbitals lie farther
than $\Delta$ from the Fermi energy.
This effective temperature provides an equilibrium
benchmark without assuming thermalization of the
prepared state.

\section{Coherent control of the filling without bath resets}
\label{sec:SM_filling}

In this section, we derive Eq.~\eqref{eq:filling_gap} of the main text, establish the uniform Gevrey-$(1+\nu)$ single-orbital error bound along the filling-control path of Eq.~\eqref{eq:filling_control}, and bound the cumulative finite-time error across a sequence of $m$ reset-free filling changes when the auxiliary layer is retained.

\textit{Gap identity and adiabatic mapping.---}Suppose the system and bath are initially in the complementary joint ground state at Fermi energy $E_i \in [-\Lambda,\Lambda]$,
\begin{equation}
|\Psi_{\mathrm{GS}}(E_i)\rangle = \prod_{\epsilon_k < E_i} |S_k\rangle \prod_{\epsilon_k > E_i} |B_k\rangle,
\qquad
\Pi_{\mathrm{GS}}(E_i) = |\Psi_{\mathrm{GS}}(E_i)\rangle\langle\Psi_{\mathrm{GS}}(E_i)|,
\end{equation}
where every orbital pair $k$ lies in the singly occupied sector $Q_k = 1$ and occupies the instantaneous lower eigenstate of $h_k$ at $(\omega = E_i, A = 0)$. To tune the Fermi energy from $E_i$ to a new target $E_f \in [-\Lambda,\Lambda]$, we drive the layers along the control path of Eq.~\eqref{eq:filling_control} of the main text for $\theta \in [0,\pi]$:
\begin{equation}
\omega(\theta) = \frac{E_i + E_f}{2} - \frac{E_f - E_i}{2}\cos\theta
= E_i \cos^2\frac{\theta}{2} + E_f \sin^2\frac{\theta}{2},
\qquad
A(\theta) = \frac{|E_f - E_i|}{4}\sin\theta
= \frac{|E_f - E_i|}{2}\sin\frac{\theta}{2}\cos\frac{\theta}{2}.
\label{eq:SM_fill_path}
\end{equation}
Writing $c_\theta \equiv \cos^2(\theta/2)$ and $s_\theta \equiv \sin^2(\theta/2)$ (with $c_\theta + s_\theta = 1$), we have $\omega(\theta) - \epsilon_k = (E_i - \epsilon_k)c_\theta + (E_f - \epsilon_k)s_\theta$ and $4A(\theta)^2 = [(E_f - \epsilon_k) - (E_i - \epsilon_k)]^2 c_\theta s_\theta$. Substituting into Eq.~\eqref{eq:S_hk} gives
\begin{align}
D_k^2(\theta)
&= \big[(E_i - \epsilon_k)c_\theta + (E_f - \epsilon_k)s_\theta\big]^2
+ \big[(E_i - \epsilon_k) - (E_f - \epsilon_k)\big]^2 c_\theta s_\theta \nonumber\\
&= (E_i - \epsilon_k)^2 c_\theta(c_\theta + s_\theta)
+ (E_f - \epsilon_k)^2 s_\theta(c_\theta + s_\theta) \nonumber\\
&= (\epsilon_k - E_i)^2 \cos^2\frac{\theta}{2} + (\epsilon_k - E_f)^2 \sin^2\frac{\theta}{2},
\label{eq:SM_fill_gap}
\end{align}
which is Eq.~\eqref{eq:filling_gap} of the main text. (More generally, taking $A(\theta) = A_0 \sin\theta$ with any $A_0 \ge |E_f - E_i|/4$ adds the nonnegative term $[4A_0^2 - (E_f - E_i)^2/4]\sin^2\theta$ to $D_k^2(\theta)$.) Because $D_k^2(\theta)$ is a convex combination of its endpoint values, every orbital pair attains its exact minimum splitting at one of the two endpoints:
\begin{equation}
\min_{\theta \in [0,\pi]} D_k(\theta)
= \min\!\big(|\epsilon_k - E_i|,\, |\epsilon_k - E_f|\big)
\ge \Delta_{\min} \equiv \min(\Delta_i, \Delta_f) > 0,
\label{eq:SM_fill_mingap}
\end{equation}
provided that $\min_k |\epsilon_k - E_i| \ge \Delta_i > 0$ and $\min_k |\epsilon_k - E_f| \ge \Delta_f > 0$.

Since $D_k(\theta) \ge \Delta_{\min} > 0$ throughout $\theta \in [0,\pi]$, in the adiabatic limit each pair follows its instantaneous lower eigenbranch to the decoupled endpoint $(\omega = E_f, A = 0)$, where the lower eigenstate is $|S_k\rangle$ for $\epsilon_k < E_f$ and $|B_k\rangle$ for $\epsilon_k > E_f$. Specifically:
\begin{itemize}
\item orbitals with $\epsilon_k < \min(E_i, E_f)$ return to $|S_k\rangle$, and orbitals with $\epsilon_k > \max(E_i, E_f)$ return to $|B_k\rangle$;
\item orbitals strictly between $E_i$ and $E_f$ traverse an avoided crossing, mapping $|B_k\rangle \to |S_k\rangle$ for $E_f > E_i$ (transferring particles from the bath into the system) and $|S_k\rangle \to |B_k\rangle$ for $E_f < E_i$ (transferring particles from the system back into the bath).
\end{itemize}
Up to an irrelevant global phase, the adiabatic sweep therefore maps $|\Psi_{\mathrm{GS}}(E_i)\rangle \to |\Psi_{\mathrm{GS}}(E_f)\rangle$, preserving the complementary structure of the joint state.

\textit{Uniform Gevrey-$(1+\nu)$ single-orbital bound.---}Define $c = (E_i + E_f)/2$ and $d = (E_f - E_i)/2$. Because $E_i, E_f \in [-\Lambda,\Lambda]$, we have $|c| \le \Lambda$ and $|d| \le \Lambda$. Dropping the irrelevant scalar shift $cI$ from $h_k(\theta)$ in Eq.~\eqref{eq:S_hk} and measuring energies in units of $\Lambda$ (with rescaled duration $\tau = \Lambda T$), each pair evolves under Eq.~\eqref{eq:S_schrodinger} with $H(s) = F_{\mathrm{fill}}(\theta(s))$, where
\begin{equation}
F_{\mathrm{fill}}(\theta)
= \frac{h_k(\theta) - cI}{\Lambda}
= \begin{pmatrix}
(\epsilon_k - c)/\Lambda & \frac{|d|}{2\Lambda}\sin\theta \\[4pt]
\frac{|d|}{2\Lambda}\sin\theta & -\frac{d}{\Lambda}\cos\theta
\end{pmatrix}.
\label{eq:SM_Ffill}
\end{equation}
Write $F_{\mathrm{fill}}(\theta) = \mathrm{diag}((\epsilon_k - c)/\Lambda, 0) + (d/\Lambda) M(\theta)$, where $M(\theta)$ is the pure trigonometric matrix with entries $M_{11}=0$, $M_{12}=M_{21}=\frac{1}{2}\mathrm{sgn}(d)\sin\theta$, and $M_{22}=-\cos\theta$. For every $m \ge 0$, the eigenvalues of $M^{(m)}(\theta)$ are $\frac{1}{2}\big(-\cos^{(m)}\theta \pm \sqrt{(\cos^{(m)}\theta)^2 + (\sin^{(m)}\theta)^2}\big) = \frac{1}{2}(-\cos^{(m)}\theta \pm 1)$, so $\|M^{(m)}(\theta)\| \le 1$. Together with $|(\epsilon_k - c)/\Lambda| \le 2$ and $|d|/\Lambda \le 1$, this yields $\|F_{\mathrm{fill}}(\theta)\| \le 3$ and $\|F_{\mathrm{fill}}^{(m)}(\theta)\| \le |d|/\Lambda \le 1$ for all $m \ge 1$, independently of $k$, $L$, $E_i$, and $E_f$.

Consequently, under the Gevrey-$(1+\nu)$ schedule $\theta(s) = \pi F_\nu(s)$ of Eq.~\eqref{eq:S_Fnu}, $H(s) = F_{\mathrm{fill}}(\theta(s))$ obeys endpoint flatness and the same uniform derivative bounds~\eqref{eq:S_H_gevreynu} as Stages~I and~II. With the uniform dimensionless gap lower bound $\gamma \equiv \min(1, \Delta_{\min}/\Lambda) \in (0,1]$, the single-orbital bound~\eqref{eq:S_pk_gevreynu} applies verbatim with the same $\nu$-dependent constants $(C_\nu, b_\nu)$:
\begin{equation}
p_{\mathrm{fill},k} \le p_{\mathrm{fill}} \equiv \max_k p_{\mathrm{fill},k}
\le C_\nu \exp\!\left[-2b_\nu (\Lambda T \gamma^3)^{\frac{1}{1+\nu}}\right].
\label{eq:SM_pfill}
\end{equation}

\textit{Joint-state error bound over successive sweeps.---}When the bath is retained after Stage~II to enable subsequent reset-free sweeps, finite-time errors must be tracked on the joint system--bath state rather than only on the reduced system state. Let $\rho_{SB}^{(0)} = U_2(T_2)\rho_{SB}(T_{\mathrm{reset}})U_2(T_2)^\dagger$ be the joint state after preparing the initial Fermi sea at $E^{(0)}$ via the two-stage protocol, and let $|\Psi_{\mathrm{id}}^{(0)}\rangle = U_2(T_2)|\mathrm{vac}\rangle_S|\mathrm{full}\rangle_B$. Because the $L$ orbital pairs evolve independently from $|\mathrm{vac}\rangle_S|\mathrm{full}\rangle_B$, the joint fidelity with $|\Psi_{\mathrm{GS}}(E^{(0)})\rangle$ is $\prod_{k=1}^L (1 - p_{2,k}) \ge 1 - Lp_2$. By the pure-state trace-distance identity,
\begin{equation}
D\!\left(|\Psi_{\mathrm{id}}^{(0)}\rangle\langle\Psi_{\mathrm{id}}^{(0)}|,\, \Pi_{\mathrm{GS}}(E^{(0)})\right)
= \sqrt{1 - \prod_{k=1}^L (1 - p_{2,k})}
\le \sqrt{Lp_2}.
\label{eq:SM_joint_stage2}
\end{equation}
Combining Eq.~\eqref{eq:SM_joint_stage2} with the Stage~I and reset bounds~\eqref{eq:S_stage1_error} and~\eqref{eq:S_reset_dist} via unitary invariance of the trace distance under $U_2(T_2)$ and the triangle inequality (mirroring Eq.~\eqref{eq:S_total_error} before the partial trace) gives
\begin{equation}
D\!\left(\rho_{SB}^{(0)},\, \Pi_{\mathrm{GS}}(E^{(0)})\right)
\le \varepsilon_{\mathrm{r}} + \sqrt{Lp_1} + \sqrt{Lp_2}.
\label{eq:SM_joint_init}
\end{equation}

Now consider a sequence of $m \ge 1$ successive filling-control sweeps $E^{(0)} \to E^{(1)} \to \cdots \to E^{(m)}$, where each endpoint $E^{(j)} \in [-\Lambda,\Lambda]$ satisfies $\min_k |\epsilon_k - E^{(j)}| \ge \Delta^{(j)} > 0$. Let $U_{\mathrm{fill}}^{(j)}$ denote the joint unitary of the $j$-th sweep of duration $T^{(j)}$, with minimum endpoint gap $\Delta_{\min}^{(j)} = \min(\Delta^{(j-1)}, \Delta^{(j)})$, dimensionless gap $\gamma_j = \min(1, \Delta_{\min}^{(j)}/\Lambda)$, and maximum single-orbital error $p^{(j)}$ bounded by Eq.~\eqref{eq:SM_pfill}. Starting from the ideal complementary state $|\Psi_{\mathrm{GS}}(E^{(j-1)})\rangle$, the $L$ orbital pairs evolve independently in $Q_k = 1$, so the same pure-state identity gives
\begin{equation}
D\!\left(U_{\mathrm{fill}}^{(j)}\Pi_{\mathrm{GS}}(E^{(j-1)})U_{\mathrm{fill}}^{(j)\dagger},\, \Pi_{\mathrm{GS}}(E^{(j)})\right)
= \sqrt{1 - \prod_{k=1}^L \big(1 - p_k^{(j)}\big)}
\le \sqrt{Lp^{(j)}}.
\end{equation}
Defining $\rho_{SB}^{(j)} = U_{\mathrm{fill}}^{(j)}\rho_{SB}^{(j-1)}U_{\mathrm{fill}}^{(j)\dagger}$ and applying unitary invariance and the triangle inequality inductively over $j = 1, \dots, m$, together with contractivity under tracing out the bath at the end, yields
\begin{equation}
D\!\left(\rho_S^{(m)},\, P_{E^{(m)}}\right)
\le D\!\left(\rho_{SB}^{(m)},\, \Pi_{\mathrm{GS}}(E^{(m)})\right)
\le \varepsilon_{\mathrm{r}} + \sqrt{Lp_1} + \sqrt{Lp_2} + \sum_{j=1}^m \sqrt{Lp^{(j)}}.
\label{eq:SM_multi_error}
\end{equation}
(If the bath is traced out immediately after the final sweep $j = m$, the last term $\sqrt{Lp^{(m)}}$ can be tightened to $Lp^{(m)}$ by the same diagonal-state argument as Eq.~\eqref{eq:S_stage2_error}.) Allocating an error budget $\varepsilon/(m+3)$ to each term in Eq.~\eqref{eq:SM_multi_error} (or $\varepsilon/(m+2)$ for an ideal intermediate reset, $\varepsilon_{\mathrm{r}} = 0$) requires $p^{(j)} \le \varepsilon^2 / [(m+3)^2 L]$ (and the same for $p_1, p_2$). Inverting Eq.~\eqref{eq:SM_pfill} gives the sufficient duration of each filling-control sweep:
\begin{equation}
T^{(j)} \ge \frac{1}{\Lambda \gamma_j^3 (2b_\nu)^{1+\nu}}
\left[\log\!\left(\frac{(m+3)^2 C_\nu L}{\varepsilon^2}\right)\right]^{1+\nu}
= O\!\left(\left[\log\!\left(\frac{mL}{\varepsilon}\right)\right]^{1+\nu}\right).
\label{eq:SM_fill_time}
\end{equation}
For any fixed number of filling changes $m$ and $L$-independent $(\Lambda, \Delta^{(j)})$, both each individual sweep and the total coherent evolution time retain the polylogarithmic scaling $O([\log(L/\varepsilon)]^{1+\nu})$ without additional bath resets.

\section{Ground-state preparation without a known Fermi energy}
Suppose that the target particle number $M$ ($1\leq M<L$) is specified, while the Fermi energy $E_f$ is unknown. Order the single-particle eigenenergies as $\epsilon_1\leq\cdots\leq\epsilon_L$, and assume that $\|h\|\leq\Lambda$ and a positive lower bound $\Delta_0$ on the $M$-particle spectral gap are known,
\begin{equation}
  \epsilon_{M+1}-\epsilon_M\geq\Delta_0>0.
\end{equation}
The unique ground state of $H_S$ in the $M$-particle sector is $|\mathrm{GS}_M\rangle=d_1^\dagger\cdots d_M^\dagger|\mathrm{vac}\rangle_S$, which is selected by any stopping energy strictly between $\epsilon_M$ and $\epsilon_{M+1}$. Below, we use nondestructive measurements of the total system particle number to steer the return sweep into this ground state without knowing either gap edge.

\textit{Particle-number feedback.---}
Initialize the search interval to $[a,b]=[-\Lambda,\Lambda]$. In each trial, set the trial stopping energy to the midpoint $\mu=(a+b)/2$, initialize (or reset) the bath to its vacuum $|\mathrm{vac}\rangle_B$, and execute the two-stage protocol with $r_1=\Lambda$ and $r_2=2\Lambda$. Because the first sweep evacuates any input system state, the post-measurement system state from a failed trial can be reused directly without reinitializing the system. The evacuation sweep and intermediate reset to $|\mathrm{full}\rangle_B$ proceed as before, while the return sweep terminates at $\mu$:
\begin{equation}
  \omega_2(\theta)=\mu-r_2(1+\cos\theta),\qquad
  A_2(\theta)=\tfrac{1}{2}r_2\sin\theta.
\end{equation}
Since $|\mu|\leq\Lambda$, the choice $r_2=2\Lambda$ satisfies $r_2\geq\Lambda+|\mu|$, ensuring that the minimum instantaneous gap of every orbital $k$ along the return sweep is attained at $\theta=\pi$ and equals $|\epsilon_k-\mu|$. At $A_2=0$, we perform a nondestructive projective measurement of the total system particle number $\hat{N}_S=\sum_{j=1}^L c_j^\dagger c_j$, yielding an outcome $m\in\{0,\dots,L\}$. Measuring only the global number $\hat{N}_S$ (rather than individual site occupations) leaves the spatial coherence of $|\mathrm{GS}_M\rangle$ intact. If $m<M$, update $a\leftarrow\mu$; if $m>M$, update $b\leftarrow\mu$, and begin a new trial. If $m=M$, halt and retain the post-measurement system state.

\textit{Correctness and self-certification.---}
Because a trial energy $\mu$ may fall near or directly on a single-particle level, the return sweep need not be gapped for all orbitals. Set $w=\Delta_0/4$, and call an orbital $k$ \emph{resolved} at $\mu$ if $|\epsilon_k-\mu|\geq w$; its ideal occupation is $1$ for $\epsilon_k\leq\mu-w$ and $0$ for $\epsilon_k\geq\mu+w$. Consider first an idealized configuration in which every resolved orbital has its ideal occupation, while unresolved orbitals in $(\mu-w,\mu+w)$ may take arbitrary occupations. Define the closed interval
\begin{equation}
  I=[\epsilon_M+w,\,\epsilon_{M+1}-w],\qquad |I|\geq\Delta_0/2.
\end{equation}
If $\mu\geq\inf I$, then every orbital $k\leq M$ satisfies $\epsilon_k\leq\mu-w$ and is therefore resolved and occupied, implying $m\geq M$. By contraposition, $m<M$ implies $\mu<\inf I$, so raising the lower endpoint $a\leftarrow\mu$ preserves $I\subseteq[a,b]$. Symmetrically, if $\mu\leq\sup I$, every orbital $k>M$ satisfies $\epsilon_k\geq\mu+w$ and is resolved and empty, implying $m\leq M$; hence $m>M$ implies $\mu>\sup I$, so lowering $b\leftarrow\mu$ also preserves $I\subseteq[a,b]$.

The same two implications certify the accepted state. Since $\inf I<\sup I$, every $\mu\in\mathbb{R}$ satisfies at least one of $\mu\geq\inf I$ or $\mu\leq\sup I$. In the former case, orbitals $1,\dots,M$ are already occupied, so observing $m=M$ forces all higher orbitals to be empty; in the latter case, all orbitals $k>M$ are already empty, so $m=M$ forces all lowest $M$ orbitals to be occupied. Thus acceptance guarantees the exact configuration $|\mathrm{GS}_M\rangle$, even when $\mu$ lies close to a gap edge and unresolved orbitals are present.

Moreover, whenever $\mu\in I$, both conditions hold simultaneously and the trial must accept. After $K$ consecutive non-accepting trials, the updated interval $[a,b]$ has length $2\Lambda/2^K$, contains the closed interval $I$, and has the last tested midpoint $\mu_K\notin I$ as one of its endpoints, which forces $|I|<2\Lambda/2^K$. Since $|I|\geq\Delta_0/2$, an idealized sequence must therefore accept within
\begin{equation}
  K=\left\lceil\log_2(4\Lambda/\Delta_0)\right\rceil
\end{equation}
trials (noting $\Delta_0\leq 2\Lambda$, so $K\geq 1$). We cap the protocol at $K$ trials and declare failure if none accepts.

\textit{Finite-time guarantee.---}
Let $p_{2,w}$ denote the uniform upper bound on the misfilling probability of any resolved orbital during a return sweep starting from $|\mathrm{vac}\rangle_S|\mathrm{full}\rangle_B$. Because the orbital pairs evolve independently, the single-orbital Gevrey-$(1+\nu)$ bound of Eq.~\eqref{eq:S_pk_gevreynu} applies directly to each resolved orbital with dimensionless gap parameter $\gamma = w/r_2 = \Delta_0/(8\Lambda)$, uniformly in $\mu \in [-\Lambda, \Lambda]$ and without requiring any bound on unresolved orbitals. For the ideal vacuum input, tracing out the bath yields a product state diagonal in the eigenmode occupation basis. Defining a reference state $\tilde{\sigma}_\mu$ by correcting each resolved orbital's marginal to its ideal occupation while leaving unresolved orbitals untouched, the union bound yields trace distance at most $L p_{2,w}$ between the vacuum-input output and $\tilde{\sigma}_\mu$. For an arbitrary input system state to the trial, Eq.~\eqref{eq:S_stage1_error} and contractivity of the reset and return sweep add at most $\sqrt{L p_1}$. Including the projective number measurement $\mathcal{M}$, each actual trial channel $\mathcal{T}_\mu$ therefore satisfies
\begin{equation}
  D\bigl(\mathcal{T}_\mu(\rho),\,\tilde{\mathcal{T}}_\mu(\rho)\bigr)
  \leq e \equiv \sqrt{L p_1}+L p_{2,w}
\end{equation}
for every input state $\rho$ and every $\mu\in[-\Lambda,\Lambda]$, where $\tilde{\mathcal{T}}_\mu(\rho)=\mathcal{M}(\tilde{\sigma}_\mu)$ is the bit-corrected reference trial channel (used solely as a proof device).

In the adaptive protocol over at most $K$ trials, the classical register stores the current search interval and status flag, and each trial either halts (if already accepted) or applies $\mathcal{T}_\mu$ (versus $\tilde{\mathcal{T}}_\mu$) conditioned on the current interval midpoint $\mu$, followed by a deterministic classical update. By contractivity and a standard hybrid triangle inequality over the $K$ adaptive steps, the trace distance between the final actual and reference joint states of the system and success flag $F\in\{\mathrm{succ},\mathrm{fail}\}$ is at most $Ke$. Since the reference protocol always accepts in $P_{\mathrm{GS}}=|\mathrm{GS}_M\rangle\langle\mathrm{GS}_M|$, its final state is $\tilde{\rho}_{SF}=P_{\mathrm{GS}}\otimes|\mathrm{succ}\rangle\langle\mathrm{succ}|$, while the actual state takes the form $\rho_{SF}=p_{\mathrm{succ}}\,\rho_{S|\mathrm{succ}}\otimes|\mathrm{succ}\rangle\langle\mathrm{succ}|+(1-p_{\mathrm{succ}})\,\rho_{S|\mathrm{fail}}\otimes|\mathrm{fail}\rangle\langle\mathrm{fail}|$. Orthogonality of the flag states gives
\begin{equation}
  D(\rho_{SF},\tilde{\rho}_{SF})
  =\frac{1}{2}\bigl\|p_{\mathrm{succ}}\rho_{S|\mathrm{succ}}-P_{\mathrm{GS}}\bigr\|_1
  +\frac{1}{2}(1-p_{\mathrm{succ}})
  \leq Ke.
\end{equation}
Tracing out the system immediately yields the failure-probability bound $1-p_{\mathrm{succ}}\leq Ke$. Moreover, applying the triangle inequality to $p_{\mathrm{succ}}(\rho_{S|\mathrm{succ}}-P_{\mathrm{GS}})=(p_{\mathrm{succ}}\rho_{S|\mathrm{succ}}-P_{\mathrm{GS}})+(1-p_{\mathrm{succ}})P_{\mathrm{GS}}$ with $\|P_{\mathrm{GS}}\|_1=1$ yields $p_{\mathrm{succ}}D(\rho_{S|\mathrm{succ}},P_{\mathrm{GS}})\leq D(\rho_{SF},\tilde{\rho}_{SF})\leq Ke$, and hence
\begin{equation}
  D\!\left(\rho_{S|\mathrm{succ}},P_{\mathrm{GS}}\right)
  \leq \frac{Ke}{1-Ke}\qquad (Ke<1),
\end{equation}
where $\rho_{S|\mathrm{succ}}$ is the retained system state conditioned on acceptance (averaged over accepted histories). For any prescribed $0<\varepsilon<1$, choosing $p_1\leq\varepsilon^2/(16LK^2)$ and $p_{2,w}\leq\varepsilon/(4LK)$ ensures $Ke\leq\varepsilon/2$, giving acceptance probability $p_{\mathrm{succ}}\geq 1-\varepsilon/2$ and conditional trace-distance error $D(\rho_{S|\mathrm{succ}},P_{\mathrm{GS}})\leq \frac{\varepsilon/2}{1-\varepsilon/2}<\varepsilon$.

For fixed $\Lambda$ and $\Delta_0$, substituting these tolerances and the return-sweep clearance $w = \Delta_0/4$ (in place of $\delta_f$) into Eqs.~\eqref{eq:S_T1_T2_nu} yields a total coherent evolution time
\begin{equation}
T_{\mathrm{coh}} \le K(T_1 + T_2)
= O\!\left(K \log^{1+\nu}\frac{LK}{\varepsilon}\right)
= O\!\left(\log^{1+\nu}\frac{L}{\varepsilon}\right).
\label{eq:binary-search-time}
\end{equation}
Each trial additionally requires one intermediate bath reset to $|\mathrm{full}\rangle_B$, one global number measurement, and (for each new trial) reinitialization of the bath to $|\mathrm{vac}\rangle_B$, whose durations are counted separately from $T_{\mathrm{coh}}$. If $\Delta_0$ shrinks with $L$, its scaling enters both the trial count $K$ and the single-trial return duration $T_2$ via $\gamma = w/r_2$ in Eq.~\eqref{eq:S_T1_T2_nu}.

\section{Comparison with other known algorithms}
\label{sec:comparison}

Table~\ref{tab:comparison} compares the input requirements, physical resources, and costs of ground-state preparation protocols. Here $L$ is the number of system modes and $\varepsilon$ is the target global trace-distance error. The final column specifies the cost measure for each protocol. The quoted scalings assume fixed energy scales
and the gap and locality conditions stated for each method.

\begin{table}[htbp]
\caption{Representative ground-state preparation methods.}
\label{tab:comparison}
\centering
\small
\setlength{\tabcolsep}{0pt}
\renewcommand{\arraystretch}{1.12}
\newcommand{\cmpcell}[1]{{\raggedright #1\par}}
\begin{tabular}{@{}p{0.165\linewidth}@{\hspace{0.015\linewidth}}p{0.215\linewidth}@{\hspace{0.015\linewidth}}p{0.175\linewidth}@{\hspace{0.015\linewidth}}p{0.195\linewidth}@{\hspace{0.015\linewidth}}p{0.188\linewidth}@{}}
\hline\hline
\cmpcell{\textbf{Method}} &
\cmpcell{\textbf{Model and input}} &
\cmpcell{\textbf{Bath and resets}} &
\cmpcell{\textbf{Controls / operations}} &
\cmpcell{\textbf{Cost or guarantee}} \\
\hline
\cmpcell{Givens rotations~\cite{Jiang2018,Kivlichan2018}} &
\cmpcell{Pure Fock state; known occupied orbitals} &
\cmpcell{No bath / ---} &
\cmpcell{Two-mode gates} &
\cmpcell{$O(L)$ depth, $O(L^2)$ gates} \\
\cmpcell{Adiabatic interpolation~\cite{Albash2018,Ge2016Gevrey}} &
\cmpcell{Initial ground state and gapped path} &
\cmpcell{No bath / ---} &
\cmpcell{Interpolate $H_S$} &
\cmpcell{Time depends on path gap and derivatives} \\
\cmpcell{Spectral filtering~\cite{Lin2020,Dong2022}} &
\cmpcell{Trial state with ground-state overlap; spectral bounds} &
\cmpcell{Ancilla qubits / ---} &
\cmpcell{Block encoding or controlled evolution} &
\cmpcell{Query cost depends on gap and overlap} \\
\hline
\cmpcell{Engineered dissipation~\cite{Zhan2026Rapid}} &
\cmpcell{Arbitrary input; covered gapped fermion models} &
\cmpcell{Continuous Markovian dissipation} &
\cmpcell{Energy-filtered Lindblad jump operators} &
\cmpcell{$O(\log(L/\varepsilon))$ mixing time (rapid-mixing regime)} \\
\cmpcell{Repeated bath contacts~\cite{Ding2026Free}} &
\cmpcell{Arbitrary input; gapped free fermions} &
\cmpcell{$\Theta(L)$ modes; refreshed across rounds} &
\cmpcell{Time-dependent bath contacts (sampled frequencies)} &
\cmpcell{$\mathrm{polylog}(L/\varepsilon)$ total simulation time} \\
\cmpcell{Coherent bath contact~\cite{Yu2026Bath}} &
\cmpcell{Arbitrary input; local gapped fermions (weak interactions)} &
\cmpcell{$2L$ modes; $0$ intermediate resets} &
\cmpcell{Separate source and sink bath couplings} &
\cmpcell{$\mathrm{polylog}(L/\varepsilon)$ physical evolution time} \\
\hline
\cmpcell{\textbf{This work}, known $E_f$} &
\cmpcell{Arbitrary input; general (possibly non-local) free fermions; $\Lambda, E_f, \Delta$} &
\cmpcell{\textbf{$L$ modes; $1$ intermediate reset}} &
\cmpcell{Two uniform global controls ($H_S$ always on)} &
\cmpcell{$O([\log(L/\varepsilon)]^{1+\nu})$ coherent time ($\propto \Lambda^2/\Delta^3$)} \\
\cmpcell{\textbf{This work}, specified $M$ (unknown $E_f$)} &
\cmpcell{Arbitrary input; general free fermions; $\Lambda, M, \Delta_0$} &
\cmpcell{$L$ modes; $1$ full reset/trial + $1$ vacuum reset/retry} &
\cmpcell{Same two global controls + global $\hat{N}_S$ readout/trial} &
\cmpcell{$\le K$ trials; same coherent-time scaling (self-certified)} \\
\hline\hline
\end{tabular}
\end{table}

\textit{Input assumptions.---}
Givens circuits use the occupied orbitals to construct a basis rotation. Adiabatic interpolation requires a prepared initial ground state, and its runtime depends on the minimum gap along the chosen path. For spectral filtering, the preparation cost depends on the overlap of the trial state with the target ground state.
Our protocol accepts an arbitrary initial state and requires only spectral information: a bandwidth bound $\|h\|\leq\Lambda$, the target $E_f$, and a lower bound $\Delta$ on its distance from the single-particle spectrum. The orbital wave functions need not be known.

\textit{Bath resources.---}
Periodically refreshed auxiliaries can absorb excitations over many cycles~\cite{Polla2021,Mi2024}. For gapped free fermions, Ding \textit{et al.} prove a polylogarithmic total simulation time using a bath frequency sampled across rounds~\cite{Ding2026Free}. Yu \textit{et al.} keep separate particle-source and particle-sink channels coherent throughout a single contact~\cite{Yu2026Bath}.
In our free-fermion protocol, a single intermediate reset allows the same auxiliary mode at each site to serve first as a particle sink and then as a source.

\textit{Resource count for this protocol.---}
By particle-number conservation, evacuating a fully occupied $L$-mode system into an initially empty bath in a single sweep requires at least $L$ bath modes. Our first sweep attains this capacity bound. For known $E_f$, the protocol uses one reset of
the bath to full occupancy and requires no measurement.

For specified $M$ and a known lower bound $\Delta_0$ on $\epsilon_{M+1}-\epsilon_M$, the search uses at most $K=\lceil\log_2(4\Lambda/\Delta_0)\rceil$ trials. A run of $k\leq K$ trials uses $k$ resets to full occupancy, $k$ measurements of the total system particle number, and $k-1$ bath preparations back to vacuum between trials. These operations are counted separately from the coherent evolution time.
For fixed $\Lambda$, $\Delta_0$, and $\nu>0$, $K$ is independent of $L$ and $\varepsilon$, so the total coherent time remains $O([\log(L/\varepsilon)]^{1+\nu})$.

\end{document}